\documentclass[twocolumn,aps,prd,showpacs,nofootinbib,superscriptaddress,
preprintnumbers,floatfix,10pt]{revtex4-2}

\usepackage{amsmath}
\usepackage{amsfonts}
\usepackage{amssymb}
\usepackage{epsfig}
\usepackage{graphicx}
\usepackage{color}
\usepackage{slashed}
\usepackage{epstopdf}
\usepackage{dsfont}
\usepackage{bbold}
\usepackage{mathtools}
\usepackage{array}
\usepackage{verbatim}

\newcommand{\PreserveBackslash}[1]{\let\temp=\\#1\let\\=\temp}
\newcolumntype{C}[1]{>{\PreserveBackslash\centering}p{#1}}

\usepackage{hyperref}

\newcommand{\Eqref}[1]{Eq.~\eqref{#1}}

\newcommand{\Nf}{N_{\mathrm{f}}} 

\newcommand{\pat}{\partial_t}

\DeclareMathOperator{\U}{U}
\newcommand{\g}{\gamma} 
\newcommand{\barh}{\bar{h}}

\begin{document}
 
\preprint{} 

\title{Mean-Field Phase Diagram of the $\g_{11}$ Model} 

\author{Holger Gies}
\email{holger.gies@uni-jena.de}
\affiliation{Theoretisch-Physikalisches Institut, 
Abbe Center of Photonics, Friedrich Schiller University Jena, Max Wien 
Platz 1, 07743 Jena, Germany}
\affiliation{Helmholtz-Institut Jena, Fröbelstieg 3, D-07743 Jena, Germany}
\affiliation{GSI Helmholtzzentrum für Schwerionenforschung, Planckstr. 1, 
64291 Darmstadt, Germany} 
\author{Tim St\"aglich}
\affiliation{Theoretisch-Physikalisches Institut,
Abbe Center of Photonics, Friedrich Schiller University Jena, Max Wien
Platz 1, 07743 Jena, Germany}
\author{Yunxin Ye}
\affiliation{Theoretisch-Physikalisches Institut,
Abbe Center of Photonics, Friedrich Schiller University Jena, Max Wien
Platz 1, 07743 Jena, Germany}

\begin{abstract}
We investigate the phase diagram of an asymptotically free quantum field theory
of self-interacting relativistic Luttinger fermions at finite temperature and
chemical potential. The model features a fermionic condensate in vacuum inducing
an imaginary mass gap for the fermions, such that the thermodynamic stability of
the model is a priori unclear. Within mean-field theory, we show that the
effective potential remains real and bounded from below, even though the
fermionic quasi-particle energies are complex; also the Stefan-Boltzmann limit
is correctly recovered at high temperatures. The $\mathbb{Z}_2$ symmetry is
restored at high temperature in a second-order transition and at large chemical
potential in a first-order transition, with both lines meeting at a tricritical
point. As the model is renormalizable, the phase boundaries are universal
predictions in units of the single dynamically generated scale. At low
temperatures, we observe a cascade of first-order transitions between different
symmetry-broken phases, which arise from resonances of the complex
quasi-particle energies with the fermionic Matsubara frequencies.
\end{abstract}


\maketitle

\section{Introduction}
\label{intro}

The phase diagram of a quantum field theory as a function of temperature and
density encodes essential information about its ground state, its symmetries and
its excitation spectrum. It's exploration is therefore not only of
phenomenological interest but can also serve as a probe of the consistency and
the nonperturbative properties of a given theory.

A prominent example is given by the phase diagram of quantum chromodynamics
(QCD) and corresponding low-energy effective models in the plane of temperature
and baryon chemical potential
\cite{Nambu:1961tp,Pisarski:1983ms,Jungnickel:1995fp,Halasz:1998qr,Stephanov:1998dy,
Jakovac:2003ar,Buballa:2003qv,Schaefer:2004en,Fukushima:2010bq,Fukushima:2010ji,
Fischer:2018sdj,Fu:2019hdw,Gao:2020fbl}.
Specifically fermionic models such as the Nambu--Jona-Lasinio model or Yukawa
models such as the quark-meson model give qualitative access to the chiral phase
structure and provide estimates of critical observables. Lower-dimensional
fermionic models such as the Gross-Neveu model \cite{Gross:1974jv} have served as
paradigmatic examples, exhibiting a rich phase diagram already at the mean-field
level \cite{Wolff:1985av,Thies:2003kk,Schnetz:2004vr,Thies:2006ti,Basar:2009fg}.

Phase diagrams and critical phenomena are equally central to
condensed-matter physics. In particular, quantum materials with fermionic
low-energy excitations near Dirac or band touching points feature a variety of
interaction-induced ordered phases and quantum critical points, the universal
properties of which are governed by fermionic quantum field theories
\cite{Herbut:2006cs,Herbut:2014lfa,Janssen:2014gea}. Luttinger fermions
\cite{LuttingerPhysRev.102.1030,Abrikosov:1974a} describing electronic
excitations near quadratic band touching points in spin-orbit coupled materials
\cite{Murakami:2004zz,Moon:2012rx,Savary:2014gka} represent an example of
particular interest: owing to their quadratic dispersion, local fermionic
interactions are marginal in three spatial dimensions, giving rise to a rich
landscape of competing orders and quantum critical phenomena
\cite{Herbut:2014lfa,Janssen:2015xga,Janssen:2015jga,Boettcher:2016wft,
Janssen:2016xvc,Boettcher:2016iiv,Ray:2018gtp,Ray:2020mlg,Ray:2021moi,
Moser:2024dmq}.

Inspired by these nonrelativistic systems, relativistic Luttinger fermions have
recently been proposed as novel ingredients for quantum field theories
\cite{Gies:2023cnd}. Remarkably, such theories with quartic fermionic
self-interactions are perturbatively renormalizable and can be asymptotically
free \cite{Gies:2023cnd,Gies:2024dly}. Among a set of models with scalar
interaction channels, the so-called $\g_{11}$ model has been identified as
particularly interesting \cite{Gies:2024dly}: in addition to being
asymptotically free, it undergoes dimensional transmutation in the sense of
Coleman and Weinberg \cite{Coleman:1973jx} with an ordered low-energy phase
featuring a fermion condensate and a fermionic mass gap. A Yukawa version of
this model with a dynamical scalar field is in the same universality class and
exhibits features of self-organized criticality, with a natural separation of
scales and universal long-range observables \cite{Gies:2025pqv,Eckert:2026tgh}.
In this sense, the $\g_{11}$ model can be viewed as a four-dimensional analogue
of the Gross-Neveu model: all its predictions are regularization-independent and
can be expressed in units of a single dynamically generated scale.

A strong motivation for the present work arises from an unusual feature of the
$\g_{11}$ model: the fermionic mass gap generated in the ordered phase is
imaginary \cite{Gies:2024dly}. Similar to the fundamental degrees of freedom of
QCD, for which propagators with complex singularities have been discussed
intensely
\cite{Stingl:1985hx,Stingl:1994nk,Alkofer:2000wg,Dudal:2008sp,Hayashi:2018giz},
the physical long-range content of the model may rather be carried by bound
states such as a light $\sigma$-type scalar excitation
\cite{Gies:2024dly,Gies:2025pqv,Eckert:2026tgh}. In the vacuum, the complex structures combine
in closed fermion loops for the cases studied so far,such that momentum
integrals remain well defined \cite{Gies:2025pqv}.

However, it is a priori unclear whether this property persists in a thermal and
dense environment. At finite temperature and chemical potential, the excitations
of the system become on-shell quasi-particles populating thermal distribution
functions -- in the present case with complex quasi-particle energies. It is
thus an open question whether the thermodynamics of the model is consistent at
all, i.e., whether the grand potential remains real, whether the ground state is
thermodynamically stable, and whether basic properties such as the
Stefan-Boltzmann limit at high temperatures are recovered. For instance, a free
energy acquiring an imaginary part would signal an instability of the system, as
it is known, e.g., for theories with tachyonic modes
\cite{Nielsen:1978rm,Huang:2004bg}. Analogous questions arise for the
thermodynamics of gauge theories with complex-conjugate propagator poles, such
as the gluon plasma in the Gribov-Zwanziger framework, where the equation of
state can be formulated in terms of quasi-particles with Gribov-type dispersion
relations \cite{Zwanziger:2004np,Fukushima:2013xsa}.

In the present work, we address these questions by studying the $\g_{11}$ model
at finite temperature $T$ and chemical potential $\mu$ within mean-field
theory, which becomes exact in the limit of a large number of flavors $\Nf$.
We find that the complex quasi-particle energies always occur in
complex conjugate pairs, such that the mean-field effective potential takes the
form of the grand potential of a relativistic Fermi gas with an imaginary mass
parameter, the physical result of which is manifestly real. The effective
potential is bounded from below for all $T$ and $\mu$, and the correct
Stefan-Boltzmann limit is reproduced at high temperatures. From the viewpoint
of thermodynamics, the absence of a conventional spectral representation thus
does not lead to an inconsistency at the present level of investigation.

The resulting phase diagram in the $(\mu,T)$ plane shares many features with
those of fermionic models with a discrete chiral symmetry: the $\mathbb{Z}_2$
symmetry broken in the vacuum is restored at high temperatures in a
second-order transition and at large chemical potential in a first-order
transition, with both transition lines meeting at a tricritical point. In
addition, the complex quasi-particle energies give rise to a unique feature:
at low temperatures and finite density, resonances of the quasi-particle
energies with the shifted fermionic Matsubara frequencies induce cusps in the
effective potential, which lead to a cascade of first-order transitions between
different symmetry-broken phases. As a consequence of the renormalizability
and asymptotic freedom of the model, all these results are unique predictions
in units of the single scale of the model.

Our paper is organized as follows: In Sect.~\ref{sec:model}, we summarize the
basic properties of relativistic Luttinger fermions and the $\g_{11}$ model,
and recall its vacuum mean-field solution. The generalization of the
mean-field effective potential to finite temperature and chemical potential is
derived in Sect.~\ref{sec:oneloop}. The resulting phase structure, including
the critical behavior near the second-order line and the tricritical point as
well as a cascade of first-order transitions, is analyzed in
Sect.~\ref{sec:phases}. Conclusions are given in Sect.~\ref{sec:conc}.
Technical details of the Matsubara summation for complex quasi-particle
energies are presented in App.~\ref{app:Matsubara}.

\section{Self-interacting relativistic Luttinger fermions}
\label{sec:model}

In this section, we briefly summarize the basic definitions and properties of
relativistic Luttinger fermions and of the $\g_{11}$ model to the extent needed
for the present work. For details, we refer to
\cite{Gies:2023cnd,Gies:2024dly,Gies:2025pqv}.

\subsection{Relativistic Luttinger fermions}

The classical action of a free theory of relativistic Luttinger fermions in
4-dimensional Minkowski spacetime reads \cite{Gies:2023cnd}
\begin{equation}
 S_{\text{kin}}=\int d^4 x \left[ \bar\psi G_{\mu\nu} (i\partial^\mu) (i \partial^\nu) \psi
\right],
\label{eq:Sfree}
\end{equation}
where $\psi$ denotes a Grassmann-valued spinor with $d_\gamma$ components. For
each pair of Lorentz indices $\mu,\nu=0,\dots,3$, $G_{\mu\nu}$ is a
$d_\gamma\times d_\gamma$ matrix. With respect to the Lorentz indices, the
$G_{\mu\nu}$ are symmetric, $G_{\mu\nu}=G_{\nu\mu}$, and traceless,
$G^\mu{}_\mu=0$. They satisfy the relativistic version of the Abrikosov algebra
\cite{Abrikosov:1974a,Janssen:2015xga,Gies:2023cnd}
\begin{equation}
    \{G_{\mu\nu}, G_{\kappa\lambda}\} = - \frac{2}{3}
   g_{\mu\nu}g_{\kappa\lambda}+\frac{4}{3} (g_{\mu\kappa} g_{\nu\lambda} +
   g_{\mu\lambda}g_{\nu\kappa}),
   \label{eq:AbrikosovA}
\end{equation}
with the Minkowski metric $g=\text{diag}(+,-,-,-)$ and the right-hand side
being implicitly proportional to the identity $\mathbb{1}_{d_\gamma}$ in spinor
space. As a consequence of the algebra \eqref{eq:AbrikosovA}, the Luttinger
operator squares to the square of the Klein-Gordon operator,
$(G_{\mu\nu}\partial^\mu\partial^\nu)^2=(\partial^2)^2$, such that each spinor
component satisfies a relativistic wave equation in the free theory.

The conjugate spinor is defined as $\bar\psi=\psi^\dagger h$ in terms of a
hermitean spin metric $h=h^\dagger$. The requirement that the action is real
leads to the conditions
\begin{equation}
    \{h,G_{0i}\}=0, \quad [h,G_{ij}]=0, \quad
   [h,G_{\underline{\mu}\underline{\mu}}]=0,
   \label{eq:hcond}
\end{equation}
where underscored indices are exempted from the summation convention. Both the
Abrikosov algebra \eqref{eq:AbrikosovA} and the conditions \eqref{eq:hcond} can
be satisfied by spanning the $G_{\mu\nu}$ and $h$ in terms of the elements of a
Euclidean Dirac algebra $\{\g_A,\g_B\}=2\delta_{AB}$. While 9 elements
$\g_{1,\dots,9}$ suffice to represent the Abrikosov algebra, the existence of a
spin metric requires a $d_\gamma=32$ dimensional representation which comes
with $d_{\text{e}}=11$ anticommuting elements $\g_{1,\dots,11}$
\cite{Gies:2023cnd}. Using the explicit representation of
\cite{Gies:2023cnd,Gies:2024dly} with $G_{0i}=i\sqrt{\frac{2}{3}}\g_{A=i}$, $i=1,2,3$, and all
other $G_{\mu\nu}$ being real linear combinations of $\g_{4,\dots,9}$, the spin
metric can be chosen as
\begin{equation}
    h=\g_1 \g_2 \g_3 \g_{10}.
    \label{eq:spinmetric}
\end{equation}
With this, the action \Eqref{eq:Sfree} is Lorentz and spin-base invariant
\cite{Schroedinger:1932a,Bargmann:1932a,Weldon:2000fr,Gies:2013noa} as discussed
in \cite{Gies:2023cnd}. 

For the present work, an important property of the kinetic action
\eqref{eq:Sfree} is its invariance under global U(1) phase rotations, $\psi\to
e^{i\alpha}\psi$, $\bar\psi\to\bar\psi e^{-i\alpha}$. The associated Noether
current reads
\begin{equation}
    j^\nu = i \left( \partial_\mu \bar\psi\, G^{\mu\nu} \psi
    - \bar\psi G^{\nu\mu} \partial_\mu \psi \right),
    \label{eq:current}
\end{equation}
the zeroth component of which defines the conserved fermion number density
$n=j^0$. In contrast to the Dirac case, the density involves the time derivative
of the fields, reflecting the second-order nature of the Luttinger operator. The
fermion number is the conserved charge which couples to the chemical potential
$\mu$ when we study the system at finite density in Sect.~\ref{sec:oneloop}.

\subsection{The $\g_{11}$ model}

For the above-given choice of the Abrikosov algebra and the spin metric, there
is a remaining element $\g_{11}$ of the Euclidean Dirac algebra that
anticommutes with all $G_{\mu\nu}$ and with $\g_{10}$, but commutes with the
spin metric, $[h,\g_{11}]=0$. We use this element to define a model of $\Nf$
flavors of relativistic Luttinger fermions with a local scalar self-interaction
in the $\g_{11}$ channel \cite{Gies:2024dly}. In Minkowski spacetime, its action
reads
\begin{equation}
    S=\int d^4x \left[- \bar\psi G_{\mu\nu}\partial^\mu \partial^\nu \psi
    + \frac{\bar\lambda}{2} (\bar\psi \g_{11} \psi)^2\right],
    \label{eq:S11M}
\end{equation}
where flavor indices are suppressed, and the bilinear $(\bar\psi \g_{11}\psi)=
\bar\psi^a\g_{11}\psi^a$, $a=1,\dots,\Nf$, is understood as a flavor singlet.
The model is invariant under global U($\Nf$) flavor rotations which contain the
U(1) fermion number symmetry discussed above. Moreover, the model is invariant
under a continuous axial $\U(1)_{10}$ symmetry, $\psi\to
e^{i\vartheta\g_{10}}\psi$, $\bar\psi\to \bar\psi e^{i\vartheta\g_{10}}$.

A bare fermion mass term of the form
\begin{equation}
    \mathcal{L}_{m_\psi}= - m_\psi^2 \bar\psi \g_{11} \psi
    \label{eq:mass11}
\end{equation}
is real by virtue of $[h,\g_{11}]=0$ and is compatible with the symmetries
listed so far. However, it is forbidden by a discrete symmetry: the
$\g_{11}$ model \eqref{eq:S11M} is invariant under the combined transformation
$\psi\to-e^{i\frac{\pi}{2}\g_{11}}\psi$, $\bar\psi\to\bar\psi
e^{-i\frac{\pi}{2}\g_{11}}$ (treating $\psi$ and $\bar\psi$ as independent
variables of the quantum theory), whereas the mass term \eqref{eq:mass11}
changes sign \cite{Gies:2024dly}. The spontaneous breaking of this
$\mathbb{Z}_2$ symmetry serves as an indicator for gap formation in the
fermionic spectrum.

The mass term \eqref{eq:mass11} has unusual spectral properties. The free
dispersion relation involving the mass term reads
\begin{equation}
    (p^4 + m_\psi^4) \psi =0,
\end{equation}
which is solved by a complex conjugate pair $p^2=\pm i m_\psi^2$, each occurring
with multiplicity 16 \cite{Gies:2024dly}. Since the propagator does not admit a
conventional Lehmann-Källen representation, the existence of gapped Luttinger
fermions as asymptotic states is not expected \cite{Gies:2024dly,Gies:2025pqv}.
Nevertheless, in all calculations performed so far, the complex structures have
combined to an effective gapped $1/(p^4+m_\psi^4)$ propagator, yielding well-defined
momentum integrals that can be Wick-rotated to the Euclidean domain \cite{Gies:2025pqv}. 

At high energies, the $\g_{11}$ model is asymptotically free. The one-loop
$\beta$ function of the renormalized coupling $\lambda$ reads
\cite{Gies:2024dly,Gies:2025pqv}
\begin{equation}
    \pat \lambda = -\frac{\Nf d_\gamma - 2}{8\pi^2} \lambda^2
    \,\, \to\,\, - \frac{4\Nf}{\pi^2} \lambda^2,
    \label{eq:betalambda}
\end{equation}
where the last expression holds for $d_\gamma=32$ in the large-$\Nf$ limit. The
Gaussian fixed point is thus UV attractive in the positive coupling branch
$\lambda>0$, and the coupling grows towards the IR such that nonperturbative
phenomena such as condensate formation can be expected.

\subsection{Mean-field theory in vacuum}

In the present work, we address the long-range behavior of the model within mean-field
theory which becomes exact in the limit of large $\Nf$; since the expansion
parameter is $1/(d_\gamma \Nf)=1/(32\Nf)$, this is indeed a reasonable
approximation already for $\Nf=1$ \cite{Gies:2025pqv}.

Since the generalization to finite temperature and density in the subsequent
sections is most conveniently formulated in Euclidean spacetime, we work with
Euclidean conventions from now on. Upon a Wick rotation $x^0\to -i\tau$, the
Abrikosov algebra \eqref{eq:AbrikosovA} turns into its Euclidean version with
the metric factors $g_{\mu\nu}$ replaced by Kronecker symbols $\delta_{\mu\nu}$.
All Euclidean $G_{\mu\nu}$ can then be chosen hermitean, e.g., 
$G_{00}|_{\text{E}}= G_{00}$, $G_{0i}|_{\text{E}}= i G_{0i}$,
$G_{ij}|_{\text{E}}= -G_{ij}$, while the spin metric $h$ and the definition
$\bar\psi=\psi^\dagger h$ remain unchanged. With the weight factor $e^{iS}\to
e^{-S_{\text{E}}}$, the Euclidean action of the $\g_{11}$ model reads
\cite{Gies:2024dly,Gies:2025pqv}
\begin{equation}
    S_{\text{E}}=\int d^4x \left[- \bar\psi G_{\mu\nu}\partial_\mu \partial_\nu \psi
    - \frac{\bar\lambda}{2} (\bar\psi \g_{11}\psi)^2\right],
    \label{eq:S11E}
\end{equation}
where here and in the following $G_{\mu\nu}$ denotes the Euclidean matrices. 

For the mean-field analysis, we bilinearize the interaction by a
Hubbard-Stratonovich transformation, introducing an auxiliary real scalar field
$\phi$,
\begin{equation}
    S_{\text{aux,E}}=\int d^4x \left[- \bar\psi G_{\mu\nu}\partial_\mu \partial_\nu \psi
    - \barh \phi \bar\psi \g_{11} \psi +\frac12 \bar{m}^2 \phi^2\right].
    \label{eq:SFB11}
\end{equation}
The so-called partially bosonized action \eqref{eq:SFB11} is equivalent to
\Eqref{eq:S11E}, provided the matching condition
\begin{equation}
    \bar\lambda = \frac{\barh^2}{\bar{m}^2}
    \label{eq:matching11}
\end{equation}
holds, as can be seen, e.g., by using the equations of motion for the $\phi$
field. The discrete symmetry of the fermionic formulation translates into a
$\mathbb{Z}_2$ symmetry $\phi\to-\phi$ of the scalar field.

For a constant mean field $\phi=\phi_0$, the fermionic fluctuations can be
integrated out. The resulting fermion determinant yields the one-loop
contribution to the Euclidean effective action,
\begin{eqnarray}
    \Gamma_{1\ell} &=& -\ln\det [-G_{\mu\nu} \partial_\mu \partial_\nu
    - \barh \phi_0 \g_{11}] \nonumber\\
    &=& -\frac{1}{2} \ln\det [ (\partial^2)^2 + (\barh \phi_0)^2].
    \label{eq:Gam1ellT0}
\end{eqnarray}
The determinant can be computed using standard techniques and requires
UV regularization and renormalization, cf. \cite{Gies:2024dly}. Renormalization
can, e.g., be performed for the mass parameter in a way that is consistent with
the renormalization of the coupling \eqref{eq:betalambda} at large $\Nf$ and the matching
condition \eqref{eq:matching11}. Using $\Gamma=S_{\text{FB,E}}+\Gamma_{1\ell} = \Omega
V_{\text{eff}}(\phi_0)$ for a constant scalar field and vanishing fermionic fields, 
the renormalized effective potential can be brought into the RG invariant form
\begin{equation}
    V_{\text{eff}}(\phi_0)= \frac{\Nf d_\gamma}{2^6 \pi^2} (\barh \phi_0)^2
    \ln \frac{(\barh\phi_0)^2}{e (\barh v)^2},
    \label{eq:VeffT0}
\end{equation}
with $e$ denoting Euler's number, and $v$ being the RG-invariant nontrivial
minimum of the potential. The potential is bounded from below, and the
ground state at $\phi_0=v$ spontaneously breaks the $\mathbb{Z}_2$ symmetry.
From \Eqref{eq:SFB11}, we read off that this generates a fermionic mass term of
the form \eqref{eq:mass11} with
\begin{equation}
    m_\psi^2=\barh v,
    \label{eq:m11induced}
\end{equation}
gapping the fermionic spectrum. Since the classical $\g_{11}$ model has no
intrinsic scale, this is an example of dimensional transmutation
\cite{Coleman:1973jx}: the asymptotically free high-energy regime is connected
with an ordered low-energy phase, and the single scale $\barh v$ sets the units
for all dimensionful quantities. In the following, we use this scale as our
reference unit, $\barh v = 1$ (in units of a characteristic energy scale
squared).

The same universality class also governs a Yukawa version of the model with a
dynamical scalar field which has been shown to exhibit features of
self-organized criticality \cite{Gies:2025pqv,Eckert:2026tgh}. In the present work, we
concentrate on the mean-field level of the purely fermionic model and generalize
the analysis to finite temperature $T$ and chemical potential $\mu$.

\section{Effective potential at finite temperature and density}
\label{sec:oneloop}

Let us now generalize the mean-field analysis to finite temperature $T$ and
chemical potential $\mu$. As usual, finite temperature is implemented by
compactifying the Euclidean time direction, $\tau\in[0,\beta]$ with
$\beta=1/T$, and imposing antiperiodic boundary conditions for the fermions,
$\psi(\tau+\beta,\vec{x})=-\psi(\tau,\vec{x})$ \cite{Kapusta:2007xjq}.

The chemical potential couples to the conserved fermion number $N=\int d^3x\,
j^0$ with the density given by the zeroth component of the Noether current
\eqref{eq:current}. Since $j^0$ involves time derivatives of the fields, the
grand canonical Hamiltonian $H-\mu N$ has to be constructed with some care via
a Legendre transformation; transforming back to the Lagrangian formulation, the
resulting action is obtained by replacing the time derivative by a covariant
derivative, as for a constant imaginary temporal component of an abelian gauge
field. This is in line with the general expectation for a chemical potential
of a conserved U(1) charge \cite{Kapusta:2007xjq}. In the Euclidean, the
partially bosonized action at finite $T$ and $\mu$ is thus given by
\Eqref{eq:SFB11} with the Euclidean time integration restricted to
$\tau\in[0,\beta]$ and the derivatives replaced by $D_\mu= \partial_\mu - \mu\,
\delta_{\mu0}$. In contrast to the Dirac case, the chemical potential enters
the Luttinger operator also quadratically, $\sim \mu^2 \bar\psi G_{00}\psi$.
Still, the scalar field couples to $\mu$ only indirectly via the fermionic
fluctuations.

Integrating out the fermions for a constant mean field $\phi=\phi_0$, we
arrive at the one-loop contribution \eqref{eq:Gam1ellT0} with $\partial_\mu\to
D_\mu$. The squaring of the fermionic operator in the second line of
\Eqref{eq:Gam1ellT0} remains valid, since the components of the covariant
derivative commute, such that $(G_{\mu\nu}D_\mu D_\nu)^2=(D^2)^2$ still
follows from the Euclidean Abrikosov algebra. Evaluating the functional trace
in momentum space, the one-loop contribution
to the effective potential, $V_{1\ell}=\Gamma_{1\ell}/\Omega$ with $\Omega=\beta
V_3$, reads
\begin{equation}
    V_{1\ell} = -\frac{\Nf d_\g}{2} \, T \sum_{n\in\mathbb{Z}} \int \frac{d^3q}{(2\pi)^3}
    \ln\left[ \left(\tilde\omega_n^2 + \vec{q}^{\,2}\right)^2 + (\barh\phi_0)^2 \right],
    \label{eq:V1ellsum}
\end{equation}
where $\tilde\omega_n=\omega_n - i\mu$, and $\omega_n=(2n+1)\pi T$ denote the
fermionic Matsubara frequencies. In contrast to Dirac fermions, the argument
of the logarithm is quartic in the frequencies and momenta. However, it can be
factorized,
\begin{equation}
    \left(\tilde\omega_n^2 + \vec{q}^{\,2}\right)^2 + (\barh\phi_0)^2
    = \left(\tilde\omega_n^2 + E_q^2\right)
    \left(\tilde\omega_n^2 + E_q^{\ast 2}\right),
    \label{eq:factorization}
\end{equation}
where we have introduced the complex quasi-particle energy
\begin{equation}
    E_q= \sqrt{\vec{q}^{\,2} + i |\barh \phi_0|}, \quad \text{Re}\, E_q >0.
    \label{eq:Eq}
\end{equation}
This factorization is the finite-temperature analogue of the dispersion
relation $p^2=\pm i m_\psi^2$ discussed in Sect.~\ref{sec:model}: each of the
two factors corresponds to the operator of a relativistic fermionic mode with a
complex mass parameter $\pm i m_\psi^2$, where $m_\psi^2= |\barh\phi_0|$ for a given
mean field. Using $\tilde{\omega}_n^\ast = - \tilde{\omega}_{-n-1}$, the
contribution of the second factor is the complex conjugate of the first one after a
relabeling of the Matsubara sum. Hence, the effective potential remains real,
\begin{equation}
    V_{1\ell} = -\Nf d_\g \, \text{Re} \int \frac{d^3q}{(2\pi)^3} \,
    T \sum_{n\in\mathbb{Z}} \ln\left(\tilde\omega_n^2 + E_q^2\right).
    \label{eq:V1ellRe}
\end{equation}
The Matsubara sum can be performed by means of Poisson resummation and contour
integration in the complex frequency plane. As detailed in
App.~\ref{app:Matsubara}, we obtain for complex $E$ with $\text{Re}\, E>0$
\begin{equation}
    T \sum_{n\in\mathbb{Z}} \ln\left(\tilde\omega_n^2 + E^2\right)
    = E + T \sum_{\pm} \ln\left( 1+ e^{-\beta(E\pm\mu)}\right),
    \label{eq:Matsubarasum}
\end{equation}
up to an $E$-independent constant which does not contribute to the field
dependence of the effective potential. The first term on the right-hand side
arises from the zero-winding contribution of the Poisson resummation; it is
independent of $T$ and $\mu$ and contains the complete UV divergence. The
remaining terms are UV finite, as they are exponentially suppressed for large
momenta.

Inserting \Eqref{eq:Matsubarasum} into \Eqref{eq:V1ellRe}, the first term
reproduces the vacuum contribution of Sect.~\ref{sec:model} which we regularize
and renormalize in exactly the same way. We thus arrive at our final result for
the mean-field effective potential at finite temperature and chemical potential,
\begin{eqnarray}
    V_{\text{eff}}(\phi_0)&=&\frac{\Nf d_\gamma}{2^6 \pi^2} (\barh \phi_0)^2
    \ln \frac{(\barh\phi_0)^2}{e (\barh v)^2} \label{eq:VeffTmu}\\
    &&- \frac{\Nf d_\g T}{2\pi^2} \int_0^\infty \!\!dq\, q^2\,
    \text{Re} \sum_{\pm} \ln\left(1+ e^{-\frac{E_q\pm\mu}{T}}\right),
    \nonumber
\end{eqnarray}
Here, $v$ denotes the vacuum expectation value of the scalar field at $T=\mu=0$,
and we have dropped all field-independent terms. We have checked
\cite{Staeglich:2026MSc} that the same result is obtained by working with the
quartic operator in \Eqref{eq:V1ellsum} directly, without factorization,
performing the Poisson resummation and using a density-of-states representation
along the lines of \cite{Dunne:2009zz}.  

The thermal contribution in \Eqref{eq:VeffTmu} has the form of the grand
potential of a gas of free relativistic fermions. The role of the mass
parameter is, however, played by the purely imaginary quantity
$i|\barh\phi_0|=i m_\psi^2$, as a consequence of the $\g_{11}$ structure of the
mass term, and the physical result is given by the real part. The potential is
manifestly symmetric under $\mu\to-\mu$. For vanishing mean field and chemical
potential, the thermal part reduces to
\begin{equation}
    V_{\text{eff}}(\phi_0=0)\big|_{\mu=0}= - \frac{7\pi^2}{360} \Nf d_\g T^4,
    \label{eq:SB}
\end{equation}
corresponding to the Stefan-Boltzmann law for $2\Nf d_\g$ fermionic degrees of
freedom. The factor of 2 in comparison with the number of spinor components
is a consequence of the Luttinger operator being quadratic in the derivatives.
Similar to conventional fermion systems, we expect the thermal contribution to
favor the symmetric state $\phi_0=0$ at high temperatures, as is confirmed by
the numerical analysis below.

Finally, we note that the integrand of the thermal contribution in
\Eqref{eq:VeffTmu} can develop logarithmic singularities for $\mu\neq0$, since
the argument of the logarithm vanishes for $E_q\pm\mu = i\pi T(2n+1)$,
$n\in\mathbb{Z}$. For real momenta $q$, this happens at the discrete field
values
\begin{equation}
    |\barh\phi_0| = 2\pi \mu T \, |2n+1|, \quad \text{provided}\quad
    T\leq \frac{\mu}{\pi |2n+1|}.
    \label{eq:cusps}
\end{equation}
While the integrand remains integrable and $V_{\text{eff}}$ stays finite, the
potential is non-analytic at these field values. These features are a
consequence of the complex quasi-particle energies, becoming relevant for the
phase structure at low temperatures and finite density.

\section{Phase structure}
\label{sec:phases}

Let us now analyze the effective potential \eqref{eq:VeffTmu} as a function of
the mean field $\phi_0$ for given values of $T$ and $\mu$.  All
results are given for $\Nf=1$, $d_\g=32$ and in units of the squared fermion mass
gap at zero temperature and density, $\barh v=m_\psi^2=1$.

The remaining momentum integral in \Eqref{eq:VeffTmu} has to be performed
numerically. For this, it is advantageous to consider the derivative of the
potential with respect to $\barh\phi_0$, the zeros of which identify the
extrema of $V_{\text{eff}}$. The integrand of the derivative contains the
Fermi-Dirac distributions $n_{\text{F}}(E_q\pm\mu)$ with complex energy
arguments which have poles in the complex $q$ plane. Whenever these poles
approach the real $q$ axis, cf. \Eqref{eq:cusps}, we split the integration
domain at the corresponding values of $q$ in order to ensure numerical
stability of the quadrature. For practical reasons, we restrict our study to
$T\geq 0.02$.

\begin{figure*}[t]
\includegraphics[width=\textwidth]{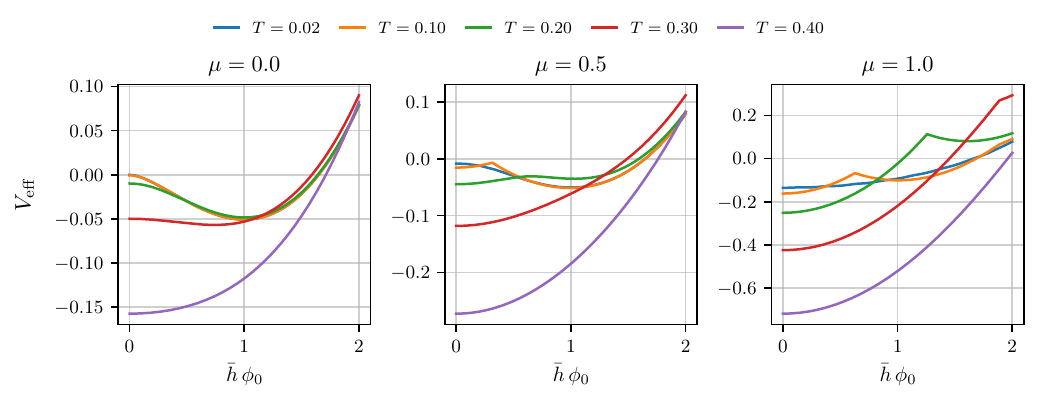}
\caption{Mean-field effective potential $V_{\text{eff}}$ of the $\g_{11}$
model as a function of the mean field $\barh\phi_0$ for chemical potentials
$\mu=0$ (left), $\mu=0.5$ (middle), and $\mu=1$ (right) for various
temperatures $T$ ($\Nf=1$, $d_\g=32$). All quantities are given in units of
$\barh v=1$. At finite $\mu$, the potential develops cusps at the field values
given by \Eqref{eq:cusps}.}
\label{fig:potentials}
\end{figure*}

Representative examples of the effective potential are shown in
Fig.~\ref{fig:potentials}. For $\mu=0$ (left panel), the potential at low
temperature is essentially identical to the vacuum potential \eqref{eq:VeffT0}
with the global minimum at $\barh\phi_0\simeq 1$. With increasing temperature,
the minimum moves continuously towards smaller field values and finally reaches
$\phi_0=0$ at a critical temperature $T_{\text{c}}\simeq 0.34$, where the
$\mathbb{Z}_2$ symmetry is restored. At $\mu=0$, the transition is thus of
second order, as it is the case for the mean-field description of chiral
symmetry restoration in conventional fermionic models such as the Gross-Neveu
model \cite{Wolff:1985av,Thies:2006ti} or the Nambu-Jona-Lasinio model
\cite{Klevansky:1992qe,Buballa:2003qv}. 

At finite chemical potential, the shape of the potential changes
qualitatively. For $\mu=0.5$ (middle panel), the low-temperature potentials
still have their global minimum at finite field values. However, the
potential develops cusps at the field values predicted by \Eqref{eq:cusps}; for
instance, for $T=0.1$, the first cusp occurs at $\barh\phi_0=2\pi \mu T
\simeq 0.31$. As a consequence, a second local minimum appears at $\phi_0=0$. With
increasing temperature, the symmetric minimum becomes energetically
favored, and the global minimum jumps discontinuously from a finite value to
$\phi_0=0$, signaling a first-order phase transition. In accordance with
\Eqref{eq:cusps}, the cusps become less pronounced for increasing temperature
and finally disappear. For $\mu=1$ (right panel), the global minimum resides at
$\phi_0=0$ for all temperatures shown, while metastable local minima at finite
field values can still occur.

\begin{figure}[t]
\includegraphics[width=0.48\textwidth]{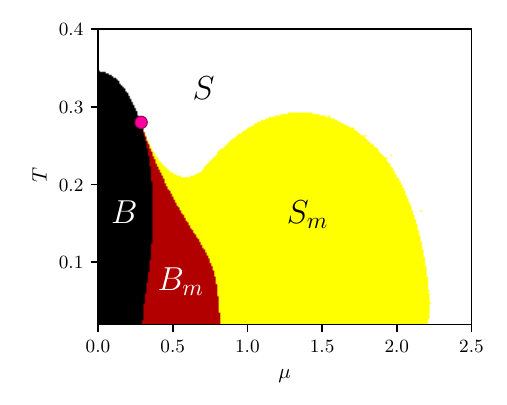}
\caption{Mean-field phase diagram of the $\g_{11}$ model in the $(\mu,T)$
plane for $\Nf=1$, $d_\g=32$, in units of $\barh v=1$. In the regions $B$
(black) and $S$ (white), the effective potential has a single minimum at
$\phi_0\neq0$ (broken phase) and at $\phi_0=0$ (symmetric phase),
respectively. In the regions $B_{m}$ (red) and $S_{m}$ (yellow), the potential
exhibits several local minima, with the global minimum being located at
$\phi_0\neq0$ and at $\phi_0=0$, respectively. The second-order transition line
between $B$ and $S$ and the first-order transition line between $B_m$ and
$S_m$ meet at the tricritical point (dot) at $(\mu,T)_{\text{tc}}\simeq
(0.29,0.28)$.}
\label{fig:phasediagram}
\end{figure}

The resulting phase diagram in the $(\mu,T)$ plane is shown in
Fig.~\ref{fig:phasediagram}. In addition to the purely broken ($B$) and purely
symmetric ($S$) regions, where the potential has a single minimum, we
distinguish regions where several local minima coexist: in the region $B_m$,
the global minimum is still at $\phi_0\neq0$, while a metastable symmetric
minimum exists; in the region $S_m$, the global minimum is at $\phi_0=0$,
while metastable minima at finite field values persist. The boundaries
between $B$ and $B_m$ as well as between $S_m$ and $S$ thus correspond to the
spinodal lines of the first-order transition, whereas the regions $B_m$ and
$S_m$ do not represent separate thermodynamic phases.

For small chemical potential, the broken phase $B$ is separated from the
symmetric phase $S$ by a line of second-order transitions starting at
$T_{\text{c}}\simeq 0.34$ for $\mu=0$. For larger chemical potential, the
transition becomes of first order, separating $B_m$ from $S_m$. At our lowest
analyzed temperature $T=0.02$, the first-order transition occurs at $\mu\simeq
0.82$ which we consider as our best estimate for the critical chemical
potential. The second-order and the first-order transition lines meet at 
\begin{equation}
    (\mu,T)_{\text{tc}}\simeq (0.29,0.28).
    \label{eq:tricritical}
\end{equation}
Since the order parameter is associated with a $\mathbb{Z}_2$ symmetry, this
point is a tricritical point in the mean-field approximation. The overall
structure is reminiscent of the mean-field phase diagrams of the Gross-Neveu
model with a discrete chiral symmetry \cite{Thies:2006ti} or of chiral
models for the QCD phase diagram in the chiral limit
\cite{Schaefer:2004en,Fukushima:2010ji}, where a second-order transition line
at small densities turns into a first-order transition line at a tricritical
point. In contrast to these cases, the metastability region $S_m$ extends to
rather large values of $\mu$ and $T$ in the present model, cf.
Fig.~\ref{fig:phasediagram}. We emphasize that fluctuations of the scalar
field which are neglected in the mean-field approximation are expected to
become important near the second-order line and the tricritical point.

The nature of the second-order line and of the tricritical point can be made
more explicit by an expansion of the effective potential for small mean fields
\cite{Griffiths:1970zza,Lawrie:1984,Wolff:1985av,Asakawa:1989bq,
ZinnJustin:1989mi,Hatta:2002sj}. While the vacuum contribution in
\Eqref{eq:VeffTmu} is non-analytic at $\phi_0=0$, its logarithm is canceled by
the thermal contribution for any $T>0$: the fermionic Matsubara frequencies act
as an infrared cutoff, and $\tilde\omega_n^2+\vec{q}^{\,2}$ does not vanish also
for $\mu\neq0$. Expanding the logarithm in \Eqref{eq:V1ellsum} in powers of
$(\barh\phi_0)^2$, we obtain a conventional Landau expansion,
\begin{equation}
    V_{\text{eff}}(\phi_0)= a_2\, (\barh\phi_0)^2 + a_4\, (\barh\phi_0)^4
    + a_6\, (\barh\phi_0)^6 + \dots,
    \label{eq:Landau}
\end{equation}
where only the coefficient $a_2(T,\mu)$ requires renormalization. The higher
coefficients are UV finite and can be given in closed form,
\begin{eqnarray}
    a_4 &=& \frac{\Nf d_\g T}{128\pi} \sum_{n=0}^\infty
    \text{Re}\, (\omega_n - i\mu)^{-5}, \nonumber\\
    a_6 &=& -\frac{7\Nf d_\g T}{3072\pi} \sum_{n=0}^\infty
    \text{Re}\, (\omega_n - i\mu)^{-9}.
    \label{eq:a4a6}
\end{eqnarray}
The second-order line is determined by $a_2(T,\mu)=0$ with $a_4>0$; at $\mu=0$,
this reproduces $T_{\text{c}}\simeq0.344$. By dimensional analysis, the quartic
coefficient can be written as $a_4=T^{-4}g(\mu/T)$ with a dimensionless function
$g$. The condition $a_4=0$ thus defines a line in the $(\mu,T)$ plane, which we
find at $\mu/T\simeq1.024$, independently of the scale $\barh v$. The
intersection of this line with the second-order line yields
$(\mu,T)_{\text{tc}}\simeq (0.287,0.281)$, in agreement with
\Eqref{eq:tricritical}, and we find $a_6>0$ at this point, as required for a
tricritical point. We also note that the cusps \eqref{eq:cusps} require
$T\leq\mu/\pi\simeq0.09$ and thus do not interfere with the critical behavior
near the tricritical point.

As a consequence of the analytic Landau form \eqref{eq:Landau}, the critical
exponents take their mean-field values: along the second-order line, the
order parameter vanishes as $\phi_0\sim(T_{\text{c}}-T)^\beta$ with $\beta=1/2$,
and $\gamma=1$, $\delta=3$, $\alpha=0$ (corresponding to a jump of the
specific heat), as expected for the mean-field Ising universality class. At
the tricritical point, where $a_2=a_4=0$, the sextic term governs the
behavior, leading to the tricritical exponents $\beta_{\text{t}}=1/4$,
$\gamma_{\text{t}}=1$, $\delta_{\text{t}}=5$, $\alpha_{\text{t}}=1/2$. We have
confirmed these values numerically by fitting the location of the global
minimum of \Eqref{eq:VeffTmu} near the transition, yielding $\beta\simeq0.497$
at $\mu=0$ and $\beta_{\text{t}}\simeq0.255$ when approaching the tricritical
point along the line $a_4=0$.

\begin{figure}[t]
\includegraphics[width=0.48\textwidth]{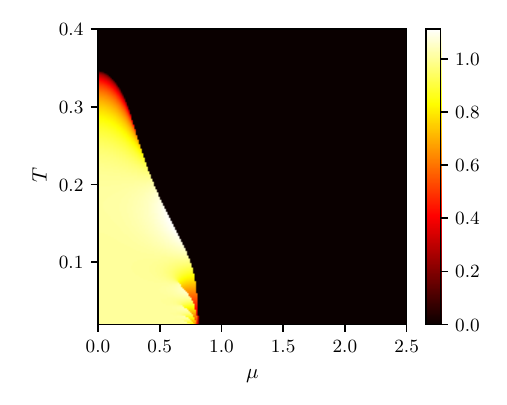}
\caption{Contour plot of the order parameter $\barh\phi_0$, i.e., the field
value at the global minimum of the effective potential, which is proportional to
the fermion condensate $\langle\bar\psi\g_{11}\psi\rangle$, in the $(\mu,T)$
plane for $\Nf=1$, $d_\g=32$, in units of $\barh v=1$.}
\label{fig:globalmin}
\end{figure}

The order parameter $\barh\phi_0$ in the $(\mu,T)$ plane is
displayed in Fig.~\ref{fig:globalmin}. It illustrates the continuous decrease of
the condensate towards the second-order line and its discontinuous jump to
zero across the first-order line. Interestingly, the condensate and thus the
fermion mass gap is not maximal at $T=\mu=0$. The order parameter reaches its
largest value $\barh\phi_0\simeq1.11$ at $(\mu,T)\simeq(0.61,0.15)$, i.e., close
to the first-order transition line, where the symmetric minimum has already
developed as a metastable state.

\begin{figure}[t]
\includegraphics[width=0.48\textwidth]{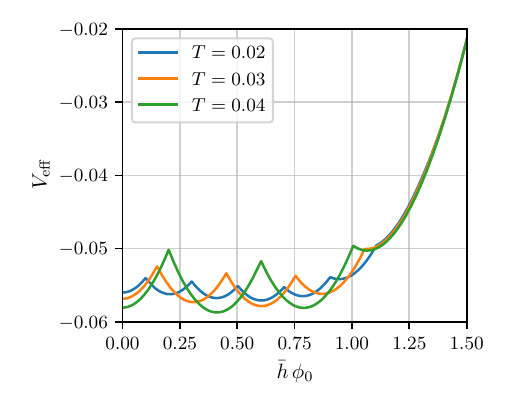}
\caption{Effective potential $V_{\text{eff}}$ for $\mu=0.8$ at low temperatures
($\Nf=1$, $d_\g=32$, units of $\barh v=1$). The cusps at the field values
\eqref{eq:cusps} separate several local minima.}
\label{fig:potentials08}
\end{figure}

At low temperatures and near the first-order transition line, the phase
diagram of Fig.~\ref{fig:globalmin} exhibits further discontinuities of the
global minimum which remains at nonzero field values. The origin of this
structure becomes visible in the effective potential at $\mu=0.8$ shown in
Fig.~\ref{fig:potentials08}: at low temperatures, the cusps of
\Eqref{eq:cusps} are closely spaced with a separation $\Delta(\barh\phi_0) = 4\pi\mu
T$ and give rise to more than two local minima. As the temperature
increases, the cusps move towards larger field values and become more
pronounced. As a consequence, the global minimum can jump between different
minima at finite field values, corresponding to first-order transitions
between different broken states.

\begin{figure}[t]
\includegraphics[width=0.48\textwidth]{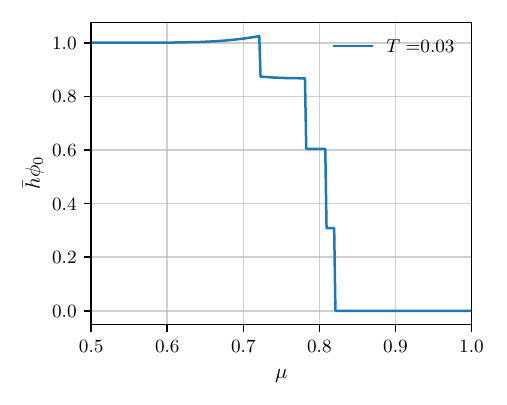}
\caption{Order parameter $\barh\phi_0$, i.e., location of the global minimum of
the effective potential, as a function of the chemical potential $\mu$ at fixed
temperature $T=0.03$ ($\Nf=1$, $d_\g=32$, units of $\barh v=1$). Before the
symmetric phase is reached at $\mu\simeq0.82$, the order parameter exhibits a
cascade of discontinuous jumps between neighboring local minima, each
corresponding to a first-order transition between two symmetry-broken
phases.}
\label{fig:slice}
\end{figure}

This phenomenon becomes particularly transparent in a slice through the phase
diagram at fixed temperature. Figure~\ref{fig:slice} shows the order parameter
$\barh\phi_0$ as a function of $\mu$ for $T=0.03$. Up to $\mu\simeq0.7$, the
condensate stays close to its vacuum value and even increases slightly with
$\mu$. Subsequently, it decreases in a sequence of discontinuous steps at
$\mu\simeq 0.72$, $0.78$, $0.81$, before it finally jumps to zero at
$\mu\simeq0.82$. Each of these steps corresponds to a jump of the global
minimum to the neighboring local minimum of the effective potential, i.e.,
across one of the cusps of \Eqref{eq:cusps}. Correspondingly, the step size is
set by the cusp spacing $4\pi\mu T \simeq 0.3$, as is visible for the later
steps. The first three of these transitions thus occur between two different
symmetry-broken phases which are characterized by the same symmetry-breaking
pattern but differ in the size of the condensate and thus of the fermion mass
gap. Only the last one restores the $\mathbb{Z}_2$ symmetry.

We emphasize that such a cascade of first-order transitions within the broken
phase is a rather unusual phenomenon. In conventional fermionic models such as
Gross-Neveu or NJL-type models at mean-field level
\cite{Wolff:1985av,Asakawa:1989bq,Klevansky:1992qe,Buballa:2003qv,Thies:2006ti}
or quark-meson models
\cite{Jungnickel:1995fp,Scavenius:2000qd,Schaefer:2004en,Schaefer:2007pw,
Skokov:2010sf,Braun:2009gm,Herbst:2010rf,Fukushima:2010ji},
the condensate at low temperature typically drops to zero in a single
first-order transition (or decreases continuously).  In the present case, the
transitions are driven by the discreteness of the quasi-particle energies,
leading to a sequence of first-order transitions between phases with an
identical symmetry-breaking pattern -- analogous to isostructural transitions in
condensed-matter systems \cite{Lawson:1949ce,Allen:1982kv,Limelette:2003mt} or
the liquid-gas transition of nuclear matter
\cite{Siemens:1983lg,Pochodzalla:1995xy,Chomaz:2003dz,Fukushima:2010bq} -- occur
as isolated transition lines at best. The present cascade is reminiscent of the
oscillatory behavior of condensates at finite density in strong magnetic fields
where the discreteness of the Landau levels induces a sequence of transitions
\cite{Ebert:1999ht,Andersen:2014xxa}. Here, the discreteness arises from the
condition that the complex quasi-particle energies $E_q$ resonate with the
fermionic Matsubara frequencies shifted by the chemical potential, $E_q - \mu =
i\pi T(2n+1)$. Since the spacing of the cusps scales with $T$, the number of
transitions grows for decreasing temperature, whereas they disappear at higher
temperatures in accordance with \Eqref{eq:cusps}. As these structures are a
direct consequence of the complex quasi-particle energies of the Luttinger
fermions, it remains to be seen whether they survive the inclusion of
fluctuations beyond mean-field theory.

\section{Conclusions}
\label{sec:conc}

We have studied the $\g_{11}$ model of self-interacting relativistic Luttinger
fermions at finite temperature and chemical potential in the mean-field
approximation which becomes exact in the limit of large flavor numbers and is
expected to provide a quantitatively useful estimate already for $\Nf=1$ owing
to the large spinor dimension $d_\g=32$. This is the first study of a quantum
field theory with relativistic Luttinger fermions in a thermal and dense
environment.

The analytic structure of the model is characterized by the fact that the
fermionic mass gap generated by dimensional transmutation is imaginary in the
sense that the fermionic spectrum is gapped by a complex conjugate pair
$p^2=\pm i m_\psi^2$. At finite temperature and density, this property
manifests itself in complex quasi-particle energies $E_q=\sqrt{\vec{q}^{\,2}+i
m_\psi^2}$. Nevertheless, we find the mean-field effective potential to be
real, stable and bounded from below for all temperatures and chemical
potentials. The complex quasi-particle energies occur in complex conjugate
pairs, such that the effective potential takes the form of the grand potential
of a free relativistic Fermi gas with an imaginary mass parameter and a
manifestly real thermodynamic result. Hence, from the viewpoint of
thermodynamics, the absence of a conventional spectral representation of the
fermion propagator does not lead to any inconsistency at the present level of
investigation. In fact, the model passes basic consistency checks such as
the correct Stefan-Boltzmann limit at high temperatures.

The resulting phase diagram exhibits the familiar features of fermionic models
with a discrete chiral symmetry: the $\mathbb{Z}_2$ symmetry broken in the
vacuum is restored at high temperatures in a second-order transition and at
large chemical potential in a first-order transition; the two transition lines
are joined at a tricritical point. Despite the non-analytic vacuum potential,
the thermal contributions render the effective potential analytic at small
mean fields for any $T>0$. Correspondingly, the critical behavior is
characterized by mean-field Ising exponents along the second-order line and by
mean-field tricritical exponents at the tricritical point, as we have verified
both analytically and numerically. Qualitatively, this structure is similar to
that of Gross-Neveu models \cite{Gross:1974jv,Wolff:1985av,Thies:2006ti} or
NJL-type and quark-meson models
\cite{Nambu:1961tp,Asakawa:1989bq,Klevansky:1992qe,Halasz:1998qr,Scavenius:2000qd,
Buballa:2003qv,Schaefer:2004en,Schaefer:2007pw,Skokov:2010sf}
at mean-field level. A unique feature of the
present model is a cascade of first-order transitions between different
symmetry-broken phases at low temperatures. These transitions arise from cusps
in the effective potential that can be traced back to resonances of the
complex quasi-particle energies with the fermionic Matsubara frequencies shifted
by the chemical potential. Whether this cascade is a robust feature of the
model or an artifact of the mean-field approximation is an important question
for future studies.

We emphasize an important conceptual difference to the conventional fermionic
models: in four-dimensional spacetime, NJL-type models are perturbatively
nonrenormalizable and have to be viewed as effective field theories. Their
predictions -- including the location of phase boundaries and critical points --
depend not only on the coupling but also on the UV cutoff and the details of the
regularization prescription.  By contrast, the $\g_{11}$ model is perturbatively
renormalizable and asymptotically free in $d=4$ spacetime dimensions, sharing
these properties with the Gross-Neveu model in two dimensions. The UV
divergences of the mean-field effective potential are fully absorbed into the
renormalization of a single parameter which is traded for the scale $\barh v$ by
dimensional transmutation, while all thermal and density contributions are UV
finite. Consequently, all results presented in this work, such as the critical
temperature $T_{\text{c}}\simeq0.34\, \sqrt{\barh v}$, the location of the
tricritical point, or the critical chemical potential at low temperature, are
unique predictions of the model in units of its single scale, independently of
any regularization scheme.

Our results open several directions for future research. Most importantly,
the inclusion of fluctuations of the scalar field beyond the mean-field
approximation, e.g., by means of functional RG methods
\cite{Berges:2000ew,Pawlowski:2005xe,Gies:2006wv,Braun:2011pp,Dupuis:2020fhh}, is needed in order to
determine the true nature of the phase transitions, in particular near the
second-order line and the tricritical point. Since the critical behavior at
finite temperature is governed by an effectively three-dimensional theory of
the scalar order parameter, we expect fluctuations to drive the second-order
line into the three-dimensional Ising universality class. By contrast, $d=3$ is
the upper critical dimension of the tricritical point, such that the
mean-field tricritical exponents should persist up to logarithmic corrections.
More generally, the full effective potential, being the Legendre transform of
the Schwinger functional, has to be convex. The mean-field potential with its
cusps and multiple local minima violates this property, which has to be
restored by the bosonic fluctuations. Within the functional RG, convexity
indeed emerges dynamically in the limit of vanishing infrared regulator
\cite{Tetradis:1992qt,Litim:2006nn}. We therefore expect these
fluctuations to smoothen the cusps of \Eqref{eq:cusps} and correspondingly to
modify all phenomena that are tied to the detailed shape of the mean-field
potential, such as the metastability regions and the cascade of first-order
transitions. Convexity by itself does not eliminate first-order transitions,
however: phase coexistence then manifests itself in a flat section of the
effective potential between the coexisting minima rather than in separate
local minima. Hence, the cascade may be smoothed out or survive only in a
weakened form.
In view of the cascade of
first-order transitions, it will also be interesting to investigate the
stability of the homogeneous ground state against the formation of
inhomogeneous condensates. The latter are known to occur at mean-field level in the
Gross-Neveu model at finite density
\cite{Thies:2003kk,Schnetz:2004vr,Thies:2006ti,Basar:2008im,Basar:2009fg}
as well as in NJL and quark-meson models
\cite{Nickel:2009ke,Nickel:2009wj,Carignano:2014jla,Buballa:2014tba}, but their
existence can depend on the regularization in nonrenormalizable settings 
\cite{Buballa:2020nsi,Pannullo:2023one} and can be modified by order-parameter
fluctuations
\cite{Braun:2014fga,Hidaka:2015xza,Lee:2015bva,Roscher:2015xha,Pisarski:2018bct,
Fu:2019hdw,Lenz:2020bxk,Pisarski:2021qof,Stoll:2021ori,Haensch:2023sig,Rennecke:2025kub}. 

\section*{Acknowledgments}

We thank Jens Braun, Tim Eckert, and Marta Picciau for valuable discussions.
This work has been funded by the Deutsche Forschungsgemeinschaft (DFG) under
Grant Nos. 569836646 (GI 328/13-1). 

\appendix
\setcounter{equation}{0}
\setcounter{figure}{0}
\setcounter{table}{0}
\makeatletter
\renewcommand{\theequation}{A\arabic{equation}}
\renewcommand{\thefigure}{A\arabic{figure}}
\setcounter{secnumdepth}{3}

\section{Matsubara sum for complex quasi-particle energies}
\label{app:Matsubara}

In this appendix, we derive the result \eqref{eq:Matsubarasum} for the
fermionic Matsubara sum. Since the quasi-particle energy $E=E_q$ of
\Eqref{eq:Eq} is complex, we cannot simply rely on the standard textbook
results, but have to ensure that they can be analytically continued.

For this, it is convenient to consider the derivative of the left-hand side of
\Eqref{eq:Matsubarasum} with respect to $E$,
\begin{equation}
    \frac{\partial}{\partial E}\, T\sum_{n\in\mathbb{Z}}
    \ln\left(\tilde\omega_n^2 + E^2\right) = 2E\, \mathcal{S}(E), 
    \label{eq:SE}
\end{equation}
with the absolutely convergent sum
\begin{equation}
    \mathcal{S}(E)= T\sum_{n\in\mathbb{Z}} \frac{1}{\tilde\omega_n^2 + E^2}.
    \label{eq:SEdef}
\end{equation}
We first assume $E$ to be
real and positive, $E>0$, and, without loss of generality, $\mu\geq0$. We use the
Poisson resummation formula
\begin{equation}
    \sum_{n\in\mathbb{Z}} f(n) = \sum_{m\in\mathbb{Z}} \int_{-\infty}^\infty
    d\nu\, f(\nu)\, e^{2\pi i m \nu},
    \label{eq:Poisson}
\end{equation}
with $f(\nu)= \{[2\pi T(\nu+\frac{1}{2})-i\mu]^2+E^2\}^{-1}$. The summation
index $m$ can be interpreted as a winding number around the compactified
Euclidean time direction; for a similar strategy for Dirac fermions at finite
temperature and density, see \cite{Dunne:2009zz}. The integrand has simple
poles at
\begin{equation}
    \nu_\pm= -\frac{1}{2} + \frac{i}{2\pi T}(\mu\pm E).
    \label{eq:nupoles}
\end{equation}
While $\nu_+$ always lies in the upper half plane, $\nu_-$ lies in the upper
half plane for $E<\mu$ and in the lower half plane for $E>\mu$.

For winding numbers $m>0$ ($m<0$), the $\nu$ integration contour can be closed
in the upper (lower) half plane. Picking up the corresponding residues, we
obtain for the nonzero winding numbers
\begin{eqnarray}
    \mathcal{S}_{m\neq0}(E) &=& \frac{1}{2E} \sum_{k=1}^\infty (-1)^k
    \Big[e^{-k\beta(E+\mu)} \nonumber\\
    &&\qquad - \theta(\mu-E)\, e^{-k\beta(\mu-E)} \nonumber\\
    &&\qquad + \theta(E-\mu)\, e^{-k\beta(E-\mu)}\Big],
    \label{eq:Smneq0}
\end{eqnarray}
where the first two terms arise from $m=k>0$ and the last one from $m=-k<0$.
The zero-winding contribution can be evaluated by substituting $p_0=2\pi
T(\nu+\frac{1}{2})$ and shifting the integration contour by $p_0\to p_0+i\mu$.
For $E<\mu$, this shift crosses the pole at $p_0=i(\mu-E)$ which yields an
additional residue contribution,
\begin{equation}
    \mathcal{S}_{m=0}(E) = \int_{-\infty}^\infty \frac{dp_0}{2\pi}
    \frac{1}{(p_0-i\mu)^2+E^2}  = \frac{1}{2E}\big[1-\theta(\mu-E)\big].
    \label{eq:Sm0}
\end{equation}
Here, the $T$- and $\mu$-independent term $1/(2E)$ corresponds to the vacuum
contribution. Summing the geometric series in \Eqref{eq:Smneq0} and combining
the result with \Eqref{eq:Sm0}, the Heaviside functions cancel by virtue of
the identity $n_{\text{F}}(-x)=1-n_{\text{F}}(x)$ for the Fermi-Dirac
distribution $n_{\text{F}}(x)=1/(e^{\beta x}+1)$. In both cases $E\lessgtr\mu$,
we obtain
\begin{equation}
    2E\,\mathcal{S}(E) = 1 - n_{\text{F}}(E-\mu) - n_{\text{F}}(E+\mu).
    \label{eq:SEresult}
\end{equation}
Both sides of \Eqref{eq:SEresult} are meromorphic functions of $E$ in the half
plane $\text{Re}\, E>0$ with coinciding poles at $E=\pm\mu+i\pi T(2n+1)$.
Since they agree on the positive real axis, \Eqref{eq:SEresult} holds for all
complex $E$ with $\text{Re}\, E>0$ by analytic continuation. Integrating
\Eqref{eq:SE} with respect to $E$ finally yields
\begin{equation}
    T \sum_{n\in\mathbb{Z}} \ln\left(\tilde\omega_n^2 + E^2\right)
    = E + T \sum_{\pm} \ln\left( 1+ e^{-\beta(E\pm\mu)}\right) + c,
    \label{eq:Matsubarasumapp}
\end{equation}
where the integration constant $c$ does not depend on $E$. Requiring that the
thermal contributions vanish for infinitely heavy modes $E\to\infty$, the
constant is $T$ and $\mu$ independent and can be dropped as it does not
contribute to the field dependence of the effective potential. This proves
\Eqref{eq:Matsubarasum}.

The UV divergent term $\sim E$ originates from the vacuum part of the
zero-winding contribution. In the effective potential \eqref{eq:V1ellRe}, it
yields $-\Nf d_\g\, \text{Re}\int \frac{d^3q}{(2\pi)^3} E_q$ which agrees with
the $T=\mu=0$ result for the effective potential upon a consistent
regularization. This can most easily be seen by reversing the steps for $T\to0$,
$\mu=0$, where the Matsubara sum turns into the frequency integral $T\sum_n \to
\int \frac{dp_0}{2\pi}$, and the factorization \eqref{eq:factorization} can be
undone, leading back to the explicit representation of the fermion determinant
in momentum space.

\bibliography{bibliography}

\begin{thebibliography}{100}%
\makeatletter
\providecommand \@ifxundefined [1]{%
 \@ifx{#1\undefined}
}%
\providecommand \@ifnum [1]{%
 \ifnum #1\expandafter \@firstoftwo
 \else \expandafter \@secondoftwo
 \fi
}%
\providecommand \@ifx [1]{%
 \ifx #1\expandafter \@firstoftwo
 \else \expandafter \@secondoftwo
 \fi
}%
\providecommand \natexlab [1]{#1}%
\providecommand \enquote  [1]{``#1''}%
\providecommand \bibnamefont  [1]{#1}%
\providecommand \bibfnamefont [1]{#1}%
\providecommand \citenamefont [1]{#1}%
\providecommand \href@noop [0]{\@secondoftwo}%
\providecommand \href [0]{\begingroup \@sanitize@url \@href}%
\providecommand \@href[1]{\@@startlink{#1}\@@href}%
\providecommand \@@href[1]{\endgroup#1\@@endlink}%
\providecommand \@sanitize@url [0]{\catcode `\\12\catcode `\$12\catcode `\&12\catcode `\#12\catcode `\^12\catcode `\_12\catcode `\%12\relax}%
\providecommand \@@startlink[1]{}%
\providecommand \@@endlink[0]{}%
\providecommand \url  [0]{\begingroup\@sanitize@url \@url }%
\providecommand \@url [1]{\endgroup\@href {#1}{\urlprefix }}%
\providecommand \urlprefix  [0]{URL }%
\providecommand \Eprint [0]{\href }%
\providecommand \doibase [0]{https://doi.org/}%
\providecommand \selectlanguage [0]{\@gobble}%
\providecommand \bibinfo  [0]{\@secondoftwo}%
\providecommand \bibfield  [0]{\@secondoftwo}%
\providecommand \translation [1]{[#1]}%
\providecommand \BibitemOpen [0]{}%
\providecommand \bibitemStop [0]{}%
\providecommand \bibitemNoStop [0]{.\EOS\space}%
\providecommand \EOS [0]{\spacefactor3000\relax}%
\providecommand \BibitemShut  [1]{\csname bibitem#1\endcsname}%
\let\auto@bib@innerbib\@empty
\bibitem [{\citenamefont {Nambu}\ and\ \citenamefont {Jona-Lasinio}(1961)}]{Nambu:1961tp}%
  \BibitemOpen
  \bibfield  {author} {\bibinfo {author} {\bibfnamefont {Y.}~\bibnamefont {Nambu}}\ and\ \bibinfo {author} {\bibfnamefont {G.}~\bibnamefont {Jona-Lasinio}},\ }\bibfield  {title} {\bibinfo {title} {{Dynamical Model of Elementary Particles Based on an Analogy with Superconductivity. 1.}},\ }\href {https://doi.org/10.1103/PhysRev.122.345} {\bibfield  {journal} {\bibinfo  {journal} {Phys. Rev.}\ }\textbf {\bibinfo {volume} {122}},\ \bibinfo {pages} {345} (\bibinfo {year} {1961})}\BibitemShut {NoStop}%
\bibitem [{\citenamefont {Pisarski}\ and\ \citenamefont {Wilczek}(1984)}]{Pisarski:1983ms}%
  \BibitemOpen
  \bibfield  {author} {\bibinfo {author} {\bibfnamefont {R.~D.}\ \bibnamefont {Pisarski}}\ and\ \bibinfo {author} {\bibfnamefont {F.}~\bibnamefont {Wilczek}},\ }\bibfield  {title} {\bibinfo {title} {{Remarks on the Chiral Phase Transition in Chromodynamics}},\ }\href {https://doi.org/10.1103/PhysRevD.29.338} {\bibfield  {journal} {\bibinfo  {journal} {Phys. Rev. D}\ }\textbf {\bibinfo {volume} {29}},\ \bibinfo {pages} {338} (\bibinfo {year} {1984})}\BibitemShut {NoStop}%
\bibitem [{\citenamefont {Jungnickel}\ and\ \citenamefont {Wetterich}(1996)}]{Jungnickel:1995fp}%
  \BibitemOpen
  \bibfield  {author} {\bibinfo {author} {\bibfnamefont {D.~U.}\ \bibnamefont {Jungnickel}}\ and\ \bibinfo {author} {\bibfnamefont {C.}~\bibnamefont {Wetterich}},\ }\bibfield  {title} {\bibinfo {title} {{Effective action for the chiral quark-meson model}},\ }\href {https://doi.org/10.1103/PhysRevD.53.5142} {\bibfield  {journal} {\bibinfo  {journal} {Phys. Rev.}\ }\textbf {\bibinfo {volume} {D53}},\ \bibinfo {pages} {5142} (\bibinfo {year} {1996})},\ \Eprint {https://arxiv.org/abs/hep-ph/9505267} {arXiv:hep-ph/9505267 [hep-ph]} \BibitemShut {NoStop}%
\bibitem [{\citenamefont {Halasz}\ \emph {et~al.}(1998)\citenamefont {Halasz}, \citenamefont {Jackson}, \citenamefont {Shrock}, \citenamefont {Stephanov},\ and\ \citenamefont {Verbaarschot}}]{Halasz:1998qr}%
  \BibitemOpen
  \bibfield  {author} {\bibinfo {author} {\bibfnamefont {A.~M.}\ \bibnamefont {Halasz}}, \bibinfo {author} {\bibfnamefont {A.~D.}\ \bibnamefont {Jackson}}, \bibinfo {author} {\bibfnamefont {R.~E.}\ \bibnamefont {Shrock}}, \bibinfo {author} {\bibfnamefont {M.~A.}\ \bibnamefont {Stephanov}},\ and\ \bibinfo {author} {\bibfnamefont {J.~J.~M.}\ \bibnamefont {Verbaarschot}},\ }\bibfield  {title} {\bibinfo {title} {{On the phase diagram of QCD}},\ }\href {https://doi.org/10.1103/PhysRevD.58.096007} {\bibfield  {journal} {\bibinfo  {journal} {Phys. Rev. D}\ }\textbf {\bibinfo {volume} {58}},\ \bibinfo {pages} {096007} (\bibinfo {year} {1998})},\ \Eprint {https://arxiv.org/abs/hep-ph/9804290} {arXiv:hep-ph/9804290} \BibitemShut {NoStop}%
\bibitem [{\citenamefont {Stephanov}\ \emph {et~al.}(1998)\citenamefont {Stephanov}, \citenamefont {Rajagopal},\ and\ \citenamefont {Shuryak}}]{Stephanov:1998dy}%
  \BibitemOpen
  \bibfield  {author} {\bibinfo {author} {\bibfnamefont {M.~A.}\ \bibnamefont {Stephanov}}, \bibinfo {author} {\bibfnamefont {K.}~\bibnamefont {Rajagopal}},\ and\ \bibinfo {author} {\bibfnamefont {E.~V.}\ \bibnamefont {Shuryak}},\ }\bibfield  {title} {\bibinfo {title} {{Signatures of the tricritical point in QCD}},\ }\href {https://doi.org/10.1103/PhysRevLett.81.4816} {\bibfield  {journal} {\bibinfo  {journal} {Phys. Rev. Lett.}\ }\textbf {\bibinfo {volume} {81}},\ \bibinfo {pages} {4816} (\bibinfo {year} {1998})},\ \Eprint {https://arxiv.org/abs/hep-ph/9806219} {arXiv:hep-ph/9806219} \BibitemShut {NoStop}%
\bibitem [{\citenamefont {Jakovac}\ \emph {et~al.}(2004)\citenamefont {Jakovac}, \citenamefont {Patkos}, \citenamefont {Szep},\ and\ \citenamefont {Szepfalusy}}]{Jakovac:2003ar}%
  \BibitemOpen
  \bibfield  {author} {\bibinfo {author} {\bibfnamefont {A.}~\bibnamefont {Jakovac}}, \bibinfo {author} {\bibfnamefont {A.}~\bibnamefont {Patkos}}, \bibinfo {author} {\bibfnamefont {Z.}~\bibnamefont {Szep}},\ and\ \bibinfo {author} {\bibfnamefont {P.}~\bibnamefont {Szepfalusy}},\ }\bibfield  {title} {\bibinfo {title} {{T - mu phase diagram of the chiral quark model from a large flavor number expansion}},\ }\href {https://doi.org/10.1016/j.physletb.2004.01.008} {\bibfield  {journal} {\bibinfo  {journal} {Phys. Lett. B}\ }\textbf {\bibinfo {volume} {582}},\ \bibinfo {pages} {179} (\bibinfo {year} {2004})},\ \Eprint {https://arxiv.org/abs/hep-ph/0312088} {arXiv:hep-ph/0312088} \BibitemShut {NoStop}%
\bibitem [{\citenamefont {Buballa}(2005)}]{Buballa:2003qv}%
  \BibitemOpen
  \bibfield  {author} {\bibinfo {author} {\bibfnamefont {M.}~\bibnamefont {Buballa}},\ }\bibfield  {title} {\bibinfo {title} {{NJL model analysis of quark matter at large density}},\ }\href {https://doi.org/10.1016/j.physrep.2004.11.004} {\bibfield  {journal} {\bibinfo  {journal} {Phys. Rept.}\ }\textbf {\bibinfo {volume} {407}},\ \bibinfo {pages} {205} (\bibinfo {year} {2005})},\ \Eprint {https://arxiv.org/abs/hep-ph/0402234} {arXiv:hep-ph/0402234} \BibitemShut {NoStop}%
\bibitem [{\citenamefont {Schaefer}\ and\ \citenamefont {Wambach}(2005)}]{Schaefer:2004en}%
  \BibitemOpen
  \bibfield  {author} {\bibinfo {author} {\bibfnamefont {B.-J.}\ \bibnamefont {Schaefer}}\ and\ \bibinfo {author} {\bibfnamefont {J.}~\bibnamefont {Wambach}},\ }\bibfield  {title} {\bibinfo {title} {{The Phase diagram of the quark meson model}},\ }\href {https://doi.org/10.1016/j.nuclphysa.2005.04.012} {\bibfield  {journal} {\bibinfo  {journal} {Nucl. Phys.}\ }\textbf {\bibinfo {volume} {A757}},\ \bibinfo {pages} {479} (\bibinfo {year} {2005})},\ \Eprint {https://arxiv.org/abs/nucl-th/0403039} {arXiv:nucl-th/0403039 [nucl-th]} \BibitemShut {NoStop}%
\bibitem [{\citenamefont {Fukushima}\ and\ \citenamefont {Hatsuda}(2011)}]{Fukushima:2010bq}%
  \BibitemOpen
  \bibfield  {author} {\bibinfo {author} {\bibfnamefont {K.}~\bibnamefont {Fukushima}}\ and\ \bibinfo {author} {\bibfnamefont {T.}~\bibnamefont {Hatsuda}},\ }\bibfield  {title} {\bibinfo {title} {{The phase diagram of dense QCD}},\ }\href {https://doi.org/10.1088/0034-4885/74/1/014001} {\bibfield  {journal} {\bibinfo  {journal} {Rept. Prog. Phys.}\ }\textbf {\bibinfo {volume} {74}},\ \bibinfo {pages} {014001} (\bibinfo {year} {2011})},\ \Eprint {https://arxiv.org/abs/1005.4814} {arXiv:1005.4814 [hep-ph]} \BibitemShut {NoStop}%
\bibitem [{\citenamefont {Fukushima}\ \emph {et~al.}(2011)\citenamefont {Fukushima}, \citenamefont {Kamikado},\ and\ \citenamefont {Klein}}]{Fukushima:2010ji}%
  \BibitemOpen
  \bibfield  {author} {\bibinfo {author} {\bibfnamefont {K.}~\bibnamefont {Fukushima}}, \bibinfo {author} {\bibfnamefont {K.}~\bibnamefont {Kamikado}},\ and\ \bibinfo {author} {\bibfnamefont {B.}~\bibnamefont {Klein}},\ }\bibfield  {title} {\bibinfo {title} {{Second-order and Fluctuation-induced First-order Phase Transitions with Functional Renormalization Group Equations}},\ }\href {https://doi.org/10.1103/PhysRevD.83.116005} {\bibfield  {journal} {\bibinfo  {journal} {Phys. Rev.}\ }\textbf {\bibinfo {volume} {D83}},\ \bibinfo {pages} {116005} (\bibinfo {year} {2011})},\ \Eprint {https://arxiv.org/abs/1010.6226} {arXiv:1010.6226 [hep-ph]} \BibitemShut {NoStop}%
\bibitem [{\citenamefont {Fischer}(2019)}]{Fischer:2018sdj}%
  \BibitemOpen
  \bibfield  {author} {\bibinfo {author} {\bibfnamefont {C.~S.}\ \bibnamefont {Fischer}},\ }\bibfield  {title} {\bibinfo {title} {{QCD at finite temperature and chemical potential from Dyson{\textendash}Schwinger equations}},\ }\href {https://doi.org/10.1016/j.ppnp.2019.01.002} {\bibfield  {journal} {\bibinfo  {journal} {Prog. Part. Nucl. Phys.}\ }\textbf {\bibinfo {volume} {105}},\ \bibinfo {pages} {1} (\bibinfo {year} {2019})},\ \Eprint {https://arxiv.org/abs/1810.12938} {arXiv:1810.12938 [hep-ph]} \BibitemShut {NoStop}%
\bibitem [{\citenamefont {Fu}\ \emph {et~al.}(2020)\citenamefont {Fu}, \citenamefont {Pawlowski},\ and\ \citenamefont {Rennecke}}]{Fu:2019hdw}%
  \BibitemOpen
  \bibfield  {author} {\bibinfo {author} {\bibfnamefont {W.-j.}\ \bibnamefont {Fu}}, \bibinfo {author} {\bibfnamefont {J.~M.}\ \bibnamefont {Pawlowski}},\ and\ \bibinfo {author} {\bibfnamefont {F.}~\bibnamefont {Rennecke}},\ }\bibfield  {title} {\bibinfo {title} {{QCD phase structure at finite temperature and density}},\ }\href {https://doi.org/10.1103/PhysRevD.101.054032} {\bibfield  {journal} {\bibinfo  {journal} {Phys. Rev. D}\ }\textbf {\bibinfo {volume} {101}},\ \bibinfo {pages} {054032} (\bibinfo {year} {2020})},\ \Eprint {https://arxiv.org/abs/1909.02991} {arXiv:1909.02991 [hep-ph]} \BibitemShut {NoStop}%
\bibitem [{\citenamefont {Gao}\ and\ \citenamefont {Pawlowski}(2021)}]{Gao:2020fbl}%
  \BibitemOpen
  \bibfield  {author} {\bibinfo {author} {\bibfnamefont {F.}~\bibnamefont {Gao}}\ and\ \bibinfo {author} {\bibfnamefont {J.~M.}\ \bibnamefont {Pawlowski}},\ }\bibfield  {title} {\bibinfo {title} {{Chiral phase structure and critical end point in QCD}},\ }\href {https://doi.org/10.1016/j.physletb.2021.136584} {\bibfield  {journal} {\bibinfo  {journal} {Phys. Lett. B}\ }\textbf {\bibinfo {volume} {820}},\ \bibinfo {pages} {136584} (\bibinfo {year} {2021})},\ \Eprint {https://arxiv.org/abs/2010.13705} {arXiv:2010.13705 [hep-ph]} \BibitemShut {NoStop}%
\bibitem [{\citenamefont {Gross}\ and\ \citenamefont {Neveu}(1974)}]{Gross:1974jv}%
  \BibitemOpen
  \bibfield  {author} {\bibinfo {author} {\bibfnamefont {D.~J.}\ \bibnamefont {Gross}}\ and\ \bibinfo {author} {\bibfnamefont {A.}~\bibnamefont {Neveu}},\ }\bibfield  {title} {\bibinfo {title} {{Dynamical Symmetry Breaking in Asymptotically Free Field Theories}},\ }\href {https://doi.org/10.1103/PhysRevD.10.3235} {\bibfield  {journal} {\bibinfo  {journal} {Phys. Rev. D}\ }\textbf {\bibinfo {volume} {10}},\ \bibinfo {pages} {3235} (\bibinfo {year} {1974})}\BibitemShut {NoStop}%
\bibitem [{\citenamefont {Wolff}(1985)}]{Wolff:1985av}%
  \BibitemOpen
  \bibfield  {author} {\bibinfo {author} {\bibfnamefont {U.}~\bibnamefont {Wolff}},\ }\bibfield  {title} {\bibinfo {title} {{THE PHASE DIAGRAM OF THE INFINITE N GROSS-NEVEU MODEL AT FINITE TEMPERATURE AND CHEMICAL POTENTIAL}},\ }\href {https://doi.org/10.1016/0370-2693(85)90671-9} {\bibfield  {journal} {\bibinfo  {journal} {Phys. Lett. B}\ }\textbf {\bibinfo {volume} {157}},\ \bibinfo {pages} {303} (\bibinfo {year} {1985})}\BibitemShut {NoStop}%
\bibitem [{\citenamefont {Thies}\ and\ \citenamefont {Urlichs}(2003)}]{Thies:2003kk}%
  \BibitemOpen
  \bibfield  {author} {\bibinfo {author} {\bibfnamefont {M.}~\bibnamefont {Thies}}\ and\ \bibinfo {author} {\bibfnamefont {K.}~\bibnamefont {Urlichs}},\ }\bibfield  {title} {\bibinfo {title} {{Revised phase diagram of the Gross-Neveu model}},\ }\href {https://doi.org/10.1103/PhysRevD.67.125015} {\bibfield  {journal} {\bibinfo  {journal} {Phys. Rev. D}\ }\textbf {\bibinfo {volume} {67}},\ \bibinfo {pages} {125015} (\bibinfo {year} {2003})},\ \Eprint {https://arxiv.org/abs/hep-th/0302092} {arXiv:hep-th/0302092} \BibitemShut {NoStop}%
\bibitem [{\citenamefont {Schnetz}\ \emph {et~al.}(2004)\citenamefont {Schnetz}, \citenamefont {Thies},\ and\ \citenamefont {Urlichs}}]{Schnetz:2004vr}%
  \BibitemOpen
  \bibfield  {author} {\bibinfo {author} {\bibfnamefont {O.}~\bibnamefont {Schnetz}}, \bibinfo {author} {\bibfnamefont {M.}~\bibnamefont {Thies}},\ and\ \bibinfo {author} {\bibfnamefont {K.}~\bibnamefont {Urlichs}},\ }\bibfield  {title} {\bibinfo {title} {{Phase diagram of the Gross-Neveu model: Exact results and condensed matter precursors}},\ }\href {https://doi.org/10.1016/j.aop.2004.06.009} {\bibfield  {journal} {\bibinfo  {journal} {Annals Phys.}\ }\textbf {\bibinfo {volume} {314}},\ \bibinfo {pages} {425} (\bibinfo {year} {2004})},\ \Eprint {https://arxiv.org/abs/hep-th/0402014} {arXiv:hep-th/0402014} \BibitemShut {NoStop}%
\bibitem [{\citenamefont {Thies}(2006)}]{Thies:2006ti}%
  \BibitemOpen
  \bibfield  {author} {\bibinfo {author} {\bibfnamefont {M.}~\bibnamefont {Thies}},\ }\bibfield  {title} {\bibinfo {title} {{From relativistic quantum fields to condensed matter and back again: Updating the Gross-Neveu phase diagram}},\ }\href {https://doi.org/10.1088/0305-4470/39/41/S04} {\bibfield  {journal} {\bibinfo  {journal} {J. Phys.}\ }\textbf {\bibinfo {volume} {A39}},\ \bibinfo {pages} {12707} (\bibinfo {year} {2006})},\ \Eprint {https://arxiv.org/abs/hep-th/0601049} {arXiv:hep-th/0601049 [hep-th]} \BibitemShut {NoStop}%
\bibitem [{\citenamefont {Basar}\ \emph {et~al.}(2009)\citenamefont {Basar}, \citenamefont {Dunne},\ and\ \citenamefont {Thies}}]{Basar:2009fg}%
  \BibitemOpen
  \bibfield  {author} {\bibinfo {author} {\bibfnamefont {G.}~\bibnamefont {Basar}}, \bibinfo {author} {\bibfnamefont {G.~V.}\ \bibnamefont {Dunne}},\ and\ \bibinfo {author} {\bibfnamefont {M.}~\bibnamefont {Thies}},\ }\bibfield  {title} {\bibinfo {title} {{Inhomogeneous Condensates in the Thermodynamics of the Chiral NJL(2) model}},\ }\href {https://doi.org/10.1103/PhysRevD.79.105012} {\bibfield  {journal} {\bibinfo  {journal} {Phys. Rev. D}\ }\textbf {\bibinfo {volume} {79}},\ \bibinfo {pages} {105012} (\bibinfo {year} {2009})},\ \Eprint {https://arxiv.org/abs/0903.1868} {arXiv:0903.1868 [hep-th]} \BibitemShut {NoStop}%
\bibitem [{\citenamefont {Herbut}(2006)}]{Herbut:2006cs}%
  \BibitemOpen
  \bibfield  {author} {\bibinfo {author} {\bibfnamefont {I.~F.}\ \bibnamefont {Herbut}},\ }\bibfield  {title} {\bibinfo {title} {{Interactions and phase transitions on graphene's honeycomb lattice}},\ }\href {https://doi.org/10.1103/PhysRevLett.97.146401} {\bibfield  {journal} {\bibinfo  {journal} {Phys. Rev. Lett.}\ }\textbf {\bibinfo {volume} {97}},\ \bibinfo {pages} {146401} (\bibinfo {year} {2006})},\ \Eprint {https://arxiv.org/abs/cond-mat/0606195} {arXiv:cond-mat/0606195 [cond-mat]} \BibitemShut {NoStop}%
\bibitem [{\citenamefont {Herbut}\ and\ \citenamefont {Janssen}(2014)}]{Herbut:2014lfa}%
  \BibitemOpen
  \bibfield  {author} {\bibinfo {author} {\bibfnamefont {I.~F.}\ \bibnamefont {Herbut}}\ and\ \bibinfo {author} {\bibfnamefont {L.}~\bibnamefont {Janssen}},\ }\bibfield  {title} {\bibinfo {title} {{Topological Mott insulator in three-dimensional systems with quadratic band touching}},\ }\href {https://doi.org/10.1103/PhysRevLett.113.106401} {\bibfield  {journal} {\bibinfo  {journal} {Phys. Rev. Lett.}\ }\textbf {\bibinfo {volume} {113}},\ \bibinfo {pages} {106401} (\bibinfo {year} {2014})},\ \Eprint {https://arxiv.org/abs/1404.5721} {arXiv:1404.5721 [cond-mat.str-el]} \BibitemShut {NoStop}%
\bibitem [{\citenamefont {Janssen}\ and\ \citenamefont {Herbut}(2014)}]{Janssen:2014gea}%
  \BibitemOpen
  \bibfield  {author} {\bibinfo {author} {\bibfnamefont {L.}~\bibnamefont {Janssen}}\ and\ \bibinfo {author} {\bibfnamefont {I.~F.}\ \bibnamefont {Herbut}},\ }\bibfield  {title} {\bibinfo {title} {{Antiferromagnetic critical point on graphene's honeycomb lattice: A functional renormalization group approach}},\ }\href {https://doi.org/10.1103/PhysRevB.89.205403} {\bibfield  {journal} {\bibinfo  {journal} {Phys. Rev.}\ }\textbf {\bibinfo {volume} {B89}},\ \bibinfo {pages} {205403} (\bibinfo {year} {2014})},\ \Eprint {https://arxiv.org/abs/1402.6277} {arXiv:1402.6277 [cond-mat.str-el]} \BibitemShut {NoStop}%
\bibitem [{\citenamefont {Luttinger}(1956)}]{LuttingerPhysRev.102.1030}%
  \BibitemOpen
  \bibfield  {author} {\bibinfo {author} {\bibfnamefont {J.~M.}\ \bibnamefont {Luttinger}},\ }\bibfield  {title} {\bibinfo {title} {Quantum theory of cyclotron resonance in semiconductors: General theory},\ }\href {https://doi.org/10.1103/PhysRev.102.1030} {\bibfield  {journal} {\bibinfo  {journal} {Phys. Rev.}\ }\textbf {\bibinfo {volume} {102}},\ \bibinfo {pages} {1030} (\bibinfo {year} {1956})}\BibitemShut {NoStop}%
\bibitem [{\citenamefont {Abrikosov}(1974)}]{Abrikosov:1974a}%
  \BibitemOpen
  \bibfield  {author} {\bibinfo {author} {\bibfnamefont {A.~A.}\ \bibnamefont {Abrikosov}},\ }\bibfield  {title} {\bibinfo {title} {Calculation of critical indices for zero-gap semiconductors},\ }\href {http://www.jetp.ras.ru/cgi-bin/e/index/e/39/4/p709?a=list} {\bibfield  {journal} {\bibinfo  {journal} {Sov. Phys. JETP}\ }\textbf {\bibinfo {volume} {39}},\ \bibinfo {pages} {709} (\bibinfo {year} {1974})}\BibitemShut {NoStop}%
\bibitem [{\citenamefont {Murakami}\ \emph {et~al.}(2004)\citenamefont {Murakami}, \citenamefont {Nagosa},\ and\ \citenamefont {Zhang}}]{Murakami:2004zz}%
  \BibitemOpen
  \bibfield  {author} {\bibinfo {author} {\bibfnamefont {S.}~\bibnamefont {Murakami}}, \bibinfo {author} {\bibfnamefont {N.}~\bibnamefont {Nagosa}},\ and\ \bibinfo {author} {\bibfnamefont {S.-C.}\ \bibnamefont {Zhang}},\ }\bibfield  {title} {\bibinfo {title} {{SU (2) non-Abelian holonomy and dissipationless spin current in semiconductors}},\ }\href {https://doi.org/10.1103/PhysRevB.69.235206} {\bibfield  {journal} {\bibinfo  {journal} {Phys. Rev. B}\ }\textbf {\bibinfo {volume} {69}},\ \bibinfo {pages} {235206} (\bibinfo {year} {2004})},\ \Eprint {https://arxiv.org/abs/cond-mat/0310005} {arXiv:cond-mat/0310005} \BibitemShut {NoStop}%
\bibitem [{\citenamefont {Moon}\ \emph {et~al.}(2013)\citenamefont {Moon}, \citenamefont {Xu}, \citenamefont {Kim},\ and\ \citenamefont {Balents}}]{Moon:2012rx}%
  \BibitemOpen
  \bibfield  {author} {\bibinfo {author} {\bibfnamefont {E.-G.}\ \bibnamefont {Moon}}, \bibinfo {author} {\bibfnamefont {C.}~\bibnamefont {Xu}}, \bibinfo {author} {\bibfnamefont {Y.~B.}\ \bibnamefont {Kim}},\ and\ \bibinfo {author} {\bibfnamefont {L.}~\bibnamefont {Balents}},\ }\bibfield  {title} {\bibinfo {title} {{Non-Fermi liquid and topological states with strong spin-orbit coupling}},\ }\href {https://doi.org/10.1103/PhysRevLett.111.206401} {\bibfield  {journal} {\bibinfo  {journal} {Phys. Rev. Lett.}\ }\textbf {\bibinfo {volume} {111}},\ \bibinfo {pages} {206401} (\bibinfo {year} {2013})},\ \Eprint {https://arxiv.org/abs/1212.1168} {arXiv:1212.1168 [cond-mat.str-el]} \BibitemShut {NoStop}%
\bibitem [{\citenamefont {Savary}\ \emph {et~al.}(2014)\citenamefont {Savary}, \citenamefont {Moon},\ and\ \citenamefont {Balents}}]{Savary:2014gka}%
  \BibitemOpen
  \bibfield  {author} {\bibinfo {author} {\bibfnamefont {L.}~\bibnamefont {Savary}}, \bibinfo {author} {\bibfnamefont {E.-G.}\ \bibnamefont {Moon}},\ and\ \bibinfo {author} {\bibfnamefont {L.}~\bibnamefont {Balents}},\ }\bibfield  {title} {\bibinfo {title} {{New Type of Quantum Criticality in the Pyrochlore Iridates}},\ }\href {https://doi.org/10.1103/PhysRevX.4.041027} {\bibfield  {journal} {\bibinfo  {journal} {Phys. Rev. X}\ }\textbf {\bibinfo {volume} {4}},\ \bibinfo {pages} {041027} (\bibinfo {year} {2014})},\ \Eprint {https://arxiv.org/abs/1403.5255} {arXiv:1403.5255 [cond-mat.str-el]} \BibitemShut {NoStop}%
\bibitem [{\citenamefont {Janssen}\ and\ \citenamefont {Herbut}(2015)}]{Janssen:2015xga}%
  \BibitemOpen
  \bibfield  {author} {\bibinfo {author} {\bibfnamefont {L.}~\bibnamefont {Janssen}}\ and\ \bibinfo {author} {\bibfnamefont {I.~F.}\ \bibnamefont {Herbut}},\ }\bibfield  {title} {\bibinfo {title} {{Nematic quantum criticality in three-dimensional Fermi system with quadratic band touching}},\ }\href {https://doi.org/10.1103/PhysRevB.92.045117} {\bibfield  {journal} {\bibinfo  {journal} {Phys. Rev. B}\ }\textbf {\bibinfo {volume} {92}},\ \bibinfo {pages} {045117} (\bibinfo {year} {2015})},\ \Eprint {https://arxiv.org/abs/1503.04242} {arXiv:1503.04242 [cond-mat.str-el]} \BibitemShut {NoStop}%
\bibitem [{\citenamefont {Janssen}\ and\ \citenamefont {Herbut}(2016)}]{Janssen:2015jga}%
  \BibitemOpen
  \bibfield  {author} {\bibinfo {author} {\bibfnamefont {L.}~\bibnamefont {Janssen}}\ and\ \bibinfo {author} {\bibfnamefont {I.~F.}\ \bibnamefont {Herbut}},\ }\bibfield  {title} {\bibinfo {title} {{Excitonic instability of three-dimensional gapless semiconductors: Large-N theory}},\ }\href {https://doi.org/10.1103/PhysRevB.93.165109} {\bibfield  {journal} {\bibinfo  {journal} {Phys. Rev. B}\ }\textbf {\bibinfo {volume} {93}},\ \bibinfo {pages} {165109} (\bibinfo {year} {2016})},\ \Eprint {https://arxiv.org/abs/1509.01737} {arXiv:1509.01737 [cond-mat.str-el]} \BibitemShut {NoStop}%
\bibitem [{\citenamefont {Boettcher}\ and\ \citenamefont {Herbut}(2016)}]{Boettcher:2016wft}%
  \BibitemOpen
  \bibfield  {author} {\bibinfo {author} {\bibfnamefont {I.}~\bibnamefont {Boettcher}}\ and\ \bibinfo {author} {\bibfnamefont {I.~F.}\ \bibnamefont {Herbut}},\ }\bibfield  {title} {\bibinfo {title} {{Superconducting quantum criticality in three-dimensional Luttinger semimetals}},\ }\href {https://doi.org/10.1103/PhysRevB.93.205138} {\bibfield  {journal} {\bibinfo  {journal} {Phys. Rev. B}\ }\textbf {\bibinfo {volume} {93}},\ \bibinfo {pages} {205138} (\bibinfo {year} {2016})},\ \Eprint {https://arxiv.org/abs/1603.00031} {arXiv:1603.00031 [cond-mat.str-el]} \BibitemShut {NoStop}%
\bibitem [{\citenamefont {Janssen}\ and\ \citenamefont {Herbut}(2017)}]{Janssen:2016xvc}%
  \BibitemOpen
  \bibfield  {author} {\bibinfo {author} {\bibfnamefont {L.}~\bibnamefont {Janssen}}\ and\ \bibinfo {author} {\bibfnamefont {I.~F.}\ \bibnamefont {Herbut}},\ }\bibfield  {title} {\bibinfo {title} {{Phase diagram of electronic systems with quadratic Fermi nodes in $2 < d < 4$: $2+\epsilon$ expansion, $4-\epsilon$ expansion, and functional renormalization group}},\ }\href {https://doi.org/10.1103/PhysRevB.95.075101} {\bibfield  {journal} {\bibinfo  {journal} {Phys. Rev. B}\ }\textbf {\bibinfo {volume} {95}},\ \bibinfo {pages} {075101} (\bibinfo {year} {2017})},\ \Eprint {https://arxiv.org/abs/1611.04594} {arXiv:1611.04594 [cond-mat.str-el]} \BibitemShut {NoStop}%
\bibitem [{\citenamefont {Boettcher}\ and\ \citenamefont {Herbut}(2017)}]{Boettcher:2016iiv}%
  \BibitemOpen
  \bibfield  {author} {\bibinfo {author} {\bibfnamefont {I.}~\bibnamefont {Boettcher}}\ and\ \bibinfo {author} {\bibfnamefont {I.~F.}\ \bibnamefont {Herbut}},\ }\bibfield  {title} {\bibinfo {title} {{Anisotropy induces non-Fermi-liquid behavior and nematic magnetic order in three-dimensional Luttinger semimetals}},\ }\href {https://doi.org/10.1103/PhysRevB.95.075149} {\bibfield  {journal} {\bibinfo  {journal} {Phys. Rev. B}\ }\textbf {\bibinfo {volume} {95}},\ \bibinfo {pages} {075149} (\bibinfo {year} {2017})},\ \Eprint {https://arxiv.org/abs/1611.05904} {arXiv:1611.05904 [cond-mat.str-el]} \BibitemShut {NoStop}%
\bibitem [{\citenamefont {Ray}\ \emph {et~al.}(2018)\citenamefont {Ray}, \citenamefont {Vojta},\ and\ \citenamefont {Janssen}}]{Ray:2018gtp}%
  \BibitemOpen
  \bibfield  {author} {\bibinfo {author} {\bibfnamefont {S.}~\bibnamefont {Ray}}, \bibinfo {author} {\bibfnamefont {M.}~\bibnamefont {Vojta}},\ and\ \bibinfo {author} {\bibfnamefont {L.}~\bibnamefont {Janssen}},\ }\bibfield  {title} {\bibinfo {title} {{Quantum critical behavior of two-dimensional Fermi systems with quadratic band touching}},\ }\href {https://doi.org/10.1103/PhysRevB.98.245128} {\bibfield  {journal} {\bibinfo  {journal} {Phys. Rev. B}\ }\textbf {\bibinfo {volume} {98}},\ \bibinfo {pages} {245128} (\bibinfo {year} {2018})},\ \Eprint {https://arxiv.org/abs/1810.07695} {arXiv:1810.07695 [cond-mat.str-el]} \BibitemShut {NoStop}%
\bibitem [{\citenamefont {Ray}\ \emph {et~al.}(2020)\citenamefont {Ray}, \citenamefont {Vojta},\ and\ \citenamefont {Janssen}}]{Ray:2020mlg}%
  \BibitemOpen
  \bibfield  {author} {\bibinfo {author} {\bibfnamefont {S.}~\bibnamefont {Ray}}, \bibinfo {author} {\bibfnamefont {M.}~\bibnamefont {Vojta}},\ and\ \bibinfo {author} {\bibfnamefont {L.}~\bibnamefont {Janssen}},\ }\bibfield  {title} {\bibinfo {title} {{Soluble Fermionic Quantum Critical Point in Two Dimensions}},\ }\href {https://doi.org/10.1103/PhysRevB.102.081112} {\bibfield  {journal} {\bibinfo  {journal} {Phys. Rev. B}\ }\textbf {\bibinfo {volume} {102}},\ \bibinfo {pages} {081112} (\bibinfo {year} {2020})},\ \Eprint {https://arxiv.org/abs/2001.09155} {arXiv:2001.09155 [cond-mat.str-el]} \BibitemShut {NoStop}%
\bibitem [{\citenamefont {Ray}\ and\ \citenamefont {Janssen}(2021)}]{Ray:2021moi}%
  \BibitemOpen
  \bibfield  {author} {\bibinfo {author} {\bibfnamefont {S.}~\bibnamefont {Ray}}\ and\ \bibinfo {author} {\bibfnamefont {L.}~\bibnamefont {Janssen}},\ }\bibfield  {title} {\bibinfo {title} {{Gross-Neveu-Heisenberg criticality from competing nematic and antiferromagnetic orders in bilayer graphene}},\ }\href {https://doi.org/10.1103/PhysRevB.104.045101} {\bibfield  {journal} {\bibinfo  {journal} {Phys. Rev. B}\ }\textbf {\bibinfo {volume} {104}},\ \bibinfo {pages} {045101} (\bibinfo {year} {2021})},\ \Eprint {https://arxiv.org/abs/2104.12779} {arXiv:2104.12779 [cond-mat.str-el]} \BibitemShut {NoStop}%
\bibitem [{\citenamefont {Moser}\ and\ \citenamefont {Janssen}(2024)}]{Moser:2024dmq}%
  \BibitemOpen
  \bibfield  {author} {\bibinfo {author} {\bibfnamefont {D.~J.}\ \bibnamefont {Moser}}\ and\ \bibinfo {author} {\bibfnamefont {L.}~\bibnamefont {Janssen}},\ }\href@noop {} {\bibinfo {title} {{Continuous order-to-order quantum phase transitions from fixed-point annihilation}}} (\bibinfo {year} {2024}),\ \Eprint {https://arxiv.org/abs/2412.06890} {arXiv:2412.06890 [cond-mat.str-el]} \BibitemShut {NoStop}%
\bibitem [{\citenamefont {Gies}\ \emph {et~al.}(2024)\citenamefont {Gies}, \citenamefont {Heinzel}, \citenamefont {Laufk\"otter},\ and\ \citenamefont {Picciau}}]{Gies:2023cnd}%
  \BibitemOpen
  \bibfield  {author} {\bibinfo {author} {\bibfnamefont {H.}~\bibnamefont {Gies}}, \bibinfo {author} {\bibfnamefont {P.}~\bibnamefont {Heinzel}}, \bibinfo {author} {\bibfnamefont {J.}~\bibnamefont {Laufk\"otter}},\ and\ \bibinfo {author} {\bibfnamefont {M.}~\bibnamefont {Picciau}},\ }\bibfield  {title} {\bibinfo {title} {{Quantum field theories of relativistic Luttinger fermions}},\ }\href {https://doi.org/10.1103/PhysRevD.110.065001} {\bibfield  {journal} {\bibinfo  {journal} {Phys. Rev. D}\ }\textbf {\bibinfo {volume} {110}},\ \bibinfo {pages} {065001} (\bibinfo {year} {2024})},\ \Eprint {https://arxiv.org/abs/2312.12058} {arXiv:2312.12058 [hep-th]} \BibitemShut {NoStop}%
\bibitem [{\citenamefont {Gies}\ and\ \citenamefont {Picciau}(2025{\natexlab{a}})}]{Gies:2024dly}%
  \BibitemOpen
  \bibfield  {author} {\bibinfo {author} {\bibfnamefont {H.}~\bibnamefont {Gies}}\ and\ \bibinfo {author} {\bibfnamefont {M.}~\bibnamefont {Picciau}},\ }\bibfield  {title} {\bibinfo {title} {{Mean-field theory for self-interacting relativistic Luttinger fermions}},\ }\href {https://doi.org/10.1103/PhysRevD.111.085001} {\bibfield  {journal} {\bibinfo  {journal} {Phys. Rev. D}\ }\textbf {\bibinfo {volume} {111}},\ \bibinfo {pages} {085001} (\bibinfo {year} {2025}{\natexlab{a}})},\ \Eprint {https://arxiv.org/abs/2410.22166} {arXiv:2410.22166 [hep-th]} \BibitemShut {NoStop}%
\bibitem [{\citenamefont {Coleman}\ and\ \citenamefont {Weinberg}(1973)}]{Coleman:1973jx}%
  \BibitemOpen
  \bibfield  {author} {\bibinfo {author} {\bibfnamefont {S.~R.}\ \bibnamefont {Coleman}}\ and\ \bibinfo {author} {\bibfnamefont {E.~J.}\ \bibnamefont {Weinberg}},\ }\bibfield  {title} {\bibinfo {title} {{Radiative Corrections as the Origin of Spontaneous Symmetry Breaking}},\ }\href {https://doi.org/10.1103/PhysRevD.7.1888} {\bibfield  {journal} {\bibinfo  {journal} {Phys. Rev.}\ }\textbf {\bibinfo {volume} {D7}},\ \bibinfo {pages} {1888} (\bibinfo {year} {1973})}\BibitemShut {NoStop}%
\bibitem [{\citenamefont {Gies}\ and\ \citenamefont {Picciau}(2025{\natexlab{b}})}]{Gies:2025pqv}%
  \BibitemOpen
  \bibfield  {author} {\bibinfo {author} {\bibfnamefont {H.}~\bibnamefont {Gies}}\ and\ \bibinfo {author} {\bibfnamefont {M.}~\bibnamefont {Picciau}},\ }\bibfield  {title} {\bibinfo {title} {{Self-Organized Criticality in a Relativistic Yukawa Theory with Luttinger Fermions}},\ }\href {https://doi.org/10.1007/s10773-025-06132-0} {\bibfield  {journal} {\bibinfo  {journal} {Int. J. Theor. Phys.}\ }\textbf {\bibinfo {volume} {64}},\ \bibinfo {pages} {282} (\bibinfo {year} {2025}{\natexlab{b}})},\ \Eprint {https://arxiv.org/abs/2506.13441} {arXiv:2506.13441 [hep-th]} \BibitemShut {NoStop}%
\bibitem [{\citenamefont {Eckert}\ and\ \citenamefont {Gies}(2026)}]{Eckert:2026tgh}%
  \BibitemOpen
  \bibfield  {author} {\bibinfo {author} {\bibfnamefont {T.}~\bibnamefont {Eckert}}\ and\ \bibinfo {author} {\bibfnamefont {H.}~\bibnamefont {Gies}},\ }\href@noop {} {\bibinfo {title} {{Global effective-potential flow of a self-organized critical relativistic Luttinger-Yukawa model}}} (\bibinfo {year} {2026}),\ \Eprint {https://arxiv.org/abs/2611.41392} {arXiv:2611.41392 [hep-th]} \BibitemShut {NoStop}%
\bibitem [{\citenamefont {Stingl}(1986)}]{Stingl:1985hx}%
  \BibitemOpen
  \bibfield  {author} {\bibinfo {author} {\bibfnamefont {M.}~\bibnamefont {Stingl}},\ }\bibfield  {title} {\bibinfo {title} {{Propagation Properties and Condensate Formation of the Confined {Yang-Mills} Field}},\ }\href {https://doi.org/10.1103/PhysRevD.36.651} {\bibfield  {journal} {\bibinfo  {journal} {Phys. Rev. D}\ }\textbf {\bibinfo {volume} {34}},\ \bibinfo {pages} {3863} (\bibinfo {year} {1986})},\ \bibinfo {note} {[Erratum: Phys.Rev.D 36, 651 (1987)]}\BibitemShut {NoStop}%
\bibitem [{\citenamefont {Stingl}(1996)}]{Stingl:1994nk}%
  \BibitemOpen
  \bibfield  {author} {\bibinfo {author} {\bibfnamefont {M.}~\bibnamefont {Stingl}},\ }\bibfield  {title} {\bibinfo {title} {{A Systematic extended iterative solution for quantum chromodynamics}},\ }\href {https://doi.org/10.1007/BF01285154} {\bibfield  {journal} {\bibinfo  {journal} {Z. Phys. A}\ }\textbf {\bibinfo {volume} {353}},\ \bibinfo {pages} {423} (\bibinfo {year} {1996})},\ \Eprint {https://arxiv.org/abs/hep-th/9502157} {arXiv:hep-th/9502157} \BibitemShut {NoStop}%
\bibitem [{\citenamefont {Alkofer}\ and\ \citenamefont {von Smekal}(2001)}]{Alkofer:2000wg}%
  \BibitemOpen
  \bibfield  {author} {\bibinfo {author} {\bibfnamefont {R.}~\bibnamefont {Alkofer}}\ and\ \bibinfo {author} {\bibfnamefont {L.}~\bibnamefont {von Smekal}},\ }\bibfield  {title} {\bibinfo {title} {{The Infrared behavior of QCD Green's functions: Confinement dynamical symmetry breaking, and hadrons as relativistic bound states}},\ }\href {https://doi.org/10.1016/S0370-1573(01)00010-2} {\bibfield  {journal} {\bibinfo  {journal} {Phys. Rept.}\ }\textbf {\bibinfo {volume} {353}},\ \bibinfo {pages} {281} (\bibinfo {year} {2001})},\ \Eprint {https://arxiv.org/abs/hep-ph/0007355} {arXiv:hep-ph/0007355 [hep-ph]} \BibitemShut {NoStop}%
\bibitem [{\citenamefont {Dudal}\ \emph {et~al.}(2008)\citenamefont {Dudal}, \citenamefont {Gracey}, \citenamefont {Sorella}, \citenamefont {Vandersickel},\ and\ \citenamefont {Verschelde}}]{Dudal:2008sp}%
  \BibitemOpen
  \bibfield  {author} {\bibinfo {author} {\bibfnamefont {D.}~\bibnamefont {Dudal}}, \bibinfo {author} {\bibfnamefont {J.~A.}\ \bibnamefont {Gracey}}, \bibinfo {author} {\bibfnamefont {S.~P.}\ \bibnamefont {Sorella}}, \bibinfo {author} {\bibfnamefont {N.}~\bibnamefont {Vandersickel}},\ and\ \bibinfo {author} {\bibfnamefont {H.}~\bibnamefont {Verschelde}},\ }\bibfield  {title} {\bibinfo {title} {{A Refinement of the Gribov-Zwanziger approach in the Landau gauge: Infrared propagators in harmony with the lattice results}},\ }\href {https://doi.org/10.1103/PhysRevD.78.065047} {\bibfield  {journal} {\bibinfo  {journal} {Phys. Rev. D}\ }\textbf {\bibinfo {volume} {78}},\ \bibinfo {pages} {065047} (\bibinfo {year} {2008})},\ \Eprint {https://arxiv.org/abs/0806.4348} {arXiv:0806.4348 [hep-th]} \BibitemShut {NoStop}%
\bibitem [{\citenamefont {Hayashi}\ and\ \citenamefont {Kondo}(2019)}]{Hayashi:2018giz}%
  \BibitemOpen
  \bibfield  {author} {\bibinfo {author} {\bibfnamefont {Y.}~\bibnamefont {Hayashi}}\ and\ \bibinfo {author} {\bibfnamefont {K.-I.}\ \bibnamefont {Kondo}},\ }\bibfield  {title} {\bibinfo {title} {{Complex poles and spectral function of Yang-Mills theory}},\ }\href {https://doi.org/10.1103/PhysRevD.99.074001} {\bibfield  {journal} {\bibinfo  {journal} {Phys. Rev. D}\ }\textbf {\bibinfo {volume} {99}},\ \bibinfo {pages} {074001} (\bibinfo {year} {2019})},\ \Eprint {https://arxiv.org/abs/1812.03116} {arXiv:1812.03116 [hep-th]} \BibitemShut {NoStop}%
\bibitem [{\citenamefont {Nielsen}\ and\ \citenamefont {Olesen}(1978)}]{Nielsen:1978rm}%
  \BibitemOpen
  \bibfield  {author} {\bibinfo {author} {\bibfnamefont {N.~K.}\ \bibnamefont {Nielsen}}\ and\ \bibinfo {author} {\bibfnamefont {P.}~\bibnamefont {Olesen}},\ }\bibfield  {title} {\bibinfo {title} {{An Unstable Yang-Mills Field Mode}},\ }\href {https://doi.org/10.1016/0550-3213(78)90377-2} {\bibfield  {journal} {\bibinfo  {journal} {Nucl. Phys. B}\ }\textbf {\bibinfo {volume} {144}},\ \bibinfo {pages} {376} (\bibinfo {year} {1978})}\BibitemShut {NoStop}%
\bibitem [{\citenamefont {Huang}\ and\ \citenamefont {Shovkovy}(2004)}]{Huang:2004bg}%
  \BibitemOpen
  \bibfield  {author} {\bibinfo {author} {\bibfnamefont {M.}~\bibnamefont {Huang}}\ and\ \bibinfo {author} {\bibfnamefont {I.~A.}\ \bibnamefont {Shovkovy}},\ }\bibfield  {title} {\bibinfo {title} {{Chromomagnetic instability in dense quark matter}},\ }\href {https://doi.org/10.1103/PhysRevD.70.051501} {\bibfield  {journal} {\bibinfo  {journal} {Phys. Rev. D}\ }\textbf {\bibinfo {volume} {70}},\ \bibinfo {pages} {051501} (\bibinfo {year} {2004})},\ \Eprint {https://arxiv.org/abs/hep-ph/0407049} {arXiv:hep-ph/0407049} \BibitemShut {NoStop}%
\bibitem [{\citenamefont {Zwanziger}(2005)}]{Zwanziger:2004np}%
  \BibitemOpen
  \bibfield  {author} {\bibinfo {author} {\bibfnamefont {D.}~\bibnamefont {Zwanziger}},\ }\bibfield  {title} {\bibinfo {title} {{Equation of state of gluon plasma from fundamental modular region}},\ }\href {https://doi.org/10.1103/PhysRevLett.94.182301} {\bibfield  {journal} {\bibinfo  {journal} {Phys. Rev. Lett.}\ }\textbf {\bibinfo {volume} {94}},\ \bibinfo {pages} {182301} (\bibinfo {year} {2005})},\ \Eprint {https://arxiv.org/abs/hep-ph/0407103} {arXiv:hep-ph/0407103} \BibitemShut {NoStop}%
\bibitem [{\citenamefont {Fukushima}\ and\ \citenamefont {Su}(2013)}]{Fukushima:2013xsa}%
  \BibitemOpen
  \bibfield  {author} {\bibinfo {author} {\bibfnamefont {K.}~\bibnamefont {Fukushima}}\ and\ \bibinfo {author} {\bibfnamefont {N.}~\bibnamefont {Su}},\ }\bibfield  {title} {\bibinfo {title} {{Stabilizing perturbative Yang-Mills thermodynamics with Gribov quantization}},\ }\href {https://doi.org/10.1103/PhysRevD.88.076008} {\bibfield  {journal} {\bibinfo  {journal} {Phys. Rev. D}\ }\textbf {\bibinfo {volume} {88}},\ \bibinfo {pages} {076008} (\bibinfo {year} {2013})},\ \Eprint {https://arxiv.org/abs/1304.8004} {arXiv:1304.8004 [hep-ph]} \BibitemShut {NoStop}%
\bibitem [{\citenamefont {Schrödinger}(1932)}]{Schroedinger:1932a}%
  \BibitemOpen
  \bibfield  {author} {\bibinfo {author} {\bibfnamefont {E.}~\bibnamefont {Schrödinger}},\ }\bibfield  {title} {\bibinfo {title} {Diracsches elektron im schwerefeld i},\ }\href {https://doi.org/10.34663/9783945561317-15} {\bibfield  {journal} {\bibinfo  {journal} {Sitz.ber. Preuss. Akad. Wiss. (Berlin), Phys.-math. Kl.}\ ,\ \bibinfo {pages} {105}} (\bibinfo {year} {1932})}\BibitemShut {NoStop}%
\bibitem [{\citenamefont {Bargmann}(1932)}]{Bargmann:1932a}%
  \BibitemOpen
  \bibfield  {author} {\bibinfo {author} {\bibfnamefont {V.}~\bibnamefont {Bargmann}},\ }\bibfield  {title} {\bibinfo {title} {Bemerkungen zur allgemein-relativistischen fassung der quantentheorie},\ }\href@noop {} {\bibfield  {journal} {\bibinfo  {journal} {Sitz.ber. Preuss. Akad. Wiss. (Berlin), Phys.-math. Kl.}\ ,\ \bibinfo {pages} {346}} (\bibinfo {year} {1932})}\BibitemShut {NoStop}%
\bibitem [{\citenamefont {Weldon}(2001)}]{Weldon:2000fr}%
  \BibitemOpen
  \bibfield  {author} {\bibinfo {author} {\bibfnamefont {H.~A.}\ \bibnamefont {Weldon}},\ }\bibfield  {title} {\bibinfo {title} {{Fermions without vierbeins in curved space-time}},\ }\href {https://doi.org/10.1103/PhysRevD.63.104010} {\bibfield  {journal} {\bibinfo  {journal} {Phys. Rev. D}\ }\textbf {\bibinfo {volume} {63}},\ \bibinfo {pages} {104010} (\bibinfo {year} {2001})},\ \Eprint {https://arxiv.org/abs/gr-qc/0009086} {arXiv:gr-qc/0009086} \BibitemShut {NoStop}%
\bibitem [{\citenamefont {Gies}\ and\ \citenamefont {Lippoldt}(2014)}]{Gies:2013noa}%
  \BibitemOpen
  \bibfield  {author} {\bibinfo {author} {\bibfnamefont {H.}~\bibnamefont {Gies}}\ and\ \bibinfo {author} {\bibfnamefont {S.}~\bibnamefont {Lippoldt}},\ }\bibfield  {title} {\bibinfo {title} {{Fermions in gravity with local spin-base invariance}},\ }\href {https://doi.org/10.1103/PhysRevD.89.064040} {\bibfield  {journal} {\bibinfo  {journal} {Phys. Rev. D}\ }\textbf {\bibinfo {volume} {89}},\ \bibinfo {pages} {064040} (\bibinfo {year} {2014})},\ \Eprint {https://arxiv.org/abs/1310.2509} {arXiv:1310.2509 [hep-th]} \BibitemShut {NoStop}%
\bibitem [{\citenamefont {Kapusta}\ and\ \citenamefont {Gale}(2007)}]{Kapusta:2007xjq}%
  \BibitemOpen
  \bibfield  {author} {\bibinfo {author} {\bibfnamefont {J.~I.}\ \bibnamefont {Kapusta}}\ and\ \bibinfo {author} {\bibfnamefont {C.}~\bibnamefont {Gale}},\ }\href {https://doi.org/10.1017/9781009401968} {\emph {\bibinfo {title} {{Finite-Temperature Field Theory : Principles and Applications, 2nd edition}}}}\ (\bibinfo  {publisher} {Cambridge University Press},\ \bibinfo {year} {2007})\BibitemShut {NoStop}%
\bibitem [{\citenamefont {Stäglich}(2026)}]{Staeglich:2026MSc}%
  \BibitemOpen
  \bibfield  {author} {\bibinfo {author} {\bibfnamefont {T.}~\bibnamefont {Stäglich}},\ }\emph {\bibinfo {title} {One-loop effective potential and phase diagram of self-interacting relativistic Luttinger fermions}},\ \href {https://www.tpi.uni-jena.de/~gies/assets/theses/TimSt%c3%a4glich-Masterarbeit.pdf} {Master's thesis},\ \bibinfo  {school} {Friedrich-Schiller-Universit\"at Jena}, \bibinfo {address} {Jena} (\bibinfo {year} {2026})\BibitemShut {NoStop}%
\bibitem [{\citenamefont {Dunne}\ \emph {et~al.}(2009)\citenamefont {Dunne}, \citenamefont {Gies}, \citenamefont {Klingmuller},\ and\ \citenamefont {Langfeld}}]{Dunne:2009zz}%
  \BibitemOpen
  \bibfield  {author} {\bibinfo {author} {\bibfnamefont {G.}~\bibnamefont {Dunne}}, \bibinfo {author} {\bibfnamefont {H.}~\bibnamefont {Gies}}, \bibinfo {author} {\bibfnamefont {K.}~\bibnamefont {Klingmuller}},\ and\ \bibinfo {author} {\bibfnamefont {K.}~\bibnamefont {Langfeld}},\ }\bibfield  {title} {\bibinfo {title} {{Worldline Monte Carlo for fermion models at large N(f)}},\ }\href {https://doi.org/10.1088/1126-6708/2009/08/010} {\bibfield  {journal} {\bibinfo  {journal} {JHEP}\ }\textbf {\bibinfo {volume} {08}},\ \bibinfo {pages} {010}},\ \Eprint {https://arxiv.org/abs/0903.4421} {arXiv:0903.4421 [hep-th]} \BibitemShut {NoStop}%
\bibitem [{\citenamefont {Klevansky}(1992)}]{Klevansky:1992qe}%
  \BibitemOpen
  \bibfield  {author} {\bibinfo {author} {\bibfnamefont {S.~P.}\ \bibnamefont {Klevansky}},\ }\bibfield  {title} {\bibinfo {title} {{The Nambu-Jona-Lasinio model of quantum chromodynamics}},\ }\href {https://doi.org/10.1103/RevModPhys.64.649} {\bibfield  {journal} {\bibinfo  {journal} {Rev. Mod. Phys.}\ }\textbf {\bibinfo {volume} {64}},\ \bibinfo {pages} {649} (\bibinfo {year} {1992})}\BibitemShut {NoStop}%
\bibitem [{\citenamefont {Griffiths}(1970)}]{Griffiths:1970zza}%
  \BibitemOpen
  \bibfield  {author} {\bibinfo {author} {\bibfnamefont {R.~B.}\ \bibnamefont {Griffiths}},\ }\bibfield  {title} {\bibinfo {title} {{Thermodynamics Near the Two-Fluid Critical Mixing Point in He-3 - He-4}},\ }\href {https://doi.org/10.1103/PhysRevLett.24.715} {\bibfield  {journal} {\bibinfo  {journal} {Phys. Rev. Lett.}\ }\textbf {\bibinfo {volume} {24}},\ \bibinfo {pages} {715} (\bibinfo {year} {1970})}\BibitemShut {NoStop}%
\bibitem [{\citenamefont {Lawrie}\ and\ \citenamefont {Sarbach}(1984)}]{Lawrie:1984}%
  \BibitemOpen
  \bibfield  {author} {\bibinfo {author} {\bibfnamefont {I.~D.}\ \bibnamefont {Lawrie}}\ and\ \bibinfo {author} {\bibfnamefont {S.}~\bibnamefont {Sarbach}},\ }\bibfield  {title} {\bibinfo {title} {{Theory of tricritical points}},\ }in\ \href@noop {} {\emph {\bibinfo {booktitle} {{Phase Transitions and Critical Phenomena}}}},\ Vol.~\bibinfo {volume} {9},\ \bibinfo {editor} {edited by\ \bibinfo {editor} {\bibfnamefont {C.}~\bibnamefont {Domb}}\ and\ \bibinfo {editor} {\bibfnamefont {J.~L.}\ \bibnamefont {Lebowitz}}}\ (\bibinfo  {publisher} {Academic Press},\ \bibinfo {address} {London},\ \bibinfo {year} {1984})\ p.~\bibinfo {pages} {1}\BibitemShut {NoStop}%
\bibitem [{\citenamefont {Asakawa}\ and\ \citenamefont {Yazaki}(1989)}]{Asakawa:1989bq}%
  \BibitemOpen
  \bibfield  {author} {\bibinfo {author} {\bibfnamefont {M.}~\bibnamefont {Asakawa}}\ and\ \bibinfo {author} {\bibfnamefont {K.}~\bibnamefont {Yazaki}},\ }\bibfield  {title} {\bibinfo {title} {{Chiral Restoration at Finite Density and Temperature}},\ }\href {https://doi.org/10.1016/0375-9474(89)90002-X} {\bibfield  {journal} {\bibinfo  {journal} {Nucl. Phys. A}\ }\textbf {\bibinfo {volume} {504}},\ \bibinfo {pages} {668} (\bibinfo {year} {1989})}\BibitemShut {NoStop}%
\bibitem [{\citenamefont {Zinn-Justin}(1989)}]{ZinnJustin:1989mi}%
  \BibitemOpen
  \bibfield  {author} {\bibinfo {author} {\bibfnamefont {J.}~\bibnamefont {Zinn-Justin}},\ }\bibfield  {title} {\bibinfo {title} {{Quantum field theory and critical phenomena}},\ }\href@noop {} {\bibfield  {journal} {\bibinfo  {journal} {Int. Ser. Monogr. Phys.}\ }\textbf {\bibinfo {volume} {77}},\ \bibinfo {pages} {1} (\bibinfo {year} {1989})}\BibitemShut {NoStop}%
\bibitem [{\citenamefont {Hatta}\ and\ \citenamefont {Ikeda}(2003)}]{Hatta:2002sj}%
  \BibitemOpen
  \bibfield  {author} {\bibinfo {author} {\bibfnamefont {Y.}~\bibnamefont {Hatta}}\ and\ \bibinfo {author} {\bibfnamefont {T.}~\bibnamefont {Ikeda}},\ }\bibfield  {title} {\bibinfo {title} {{Universality, the QCD critical / tricritical point and the quark number susceptibility}},\ }\href {https://doi.org/10.1103/PhysRevD.67.014028} {\bibfield  {journal} {\bibinfo  {journal} {Phys. Rev. D}\ }\textbf {\bibinfo {volume} {67}},\ \bibinfo {pages} {014028} (\bibinfo {year} {2003})},\ \Eprint {https://arxiv.org/abs/hep-ph/0210284} {arXiv:hep-ph/0210284} \BibitemShut {NoStop}%
\bibitem [{\citenamefont {Scavenius}\ \emph {et~al.}(2001)\citenamefont {Scavenius}, \citenamefont {Mocsy}, \citenamefont {Mishustin},\ and\ \citenamefont {Rischke}}]{Scavenius:2000qd}%
  \BibitemOpen
  \bibfield  {author} {\bibinfo {author} {\bibfnamefont {O.}~\bibnamefont {Scavenius}}, \bibinfo {author} {\bibfnamefont {A.}~\bibnamefont {Mocsy}}, \bibinfo {author} {\bibfnamefont {I.~N.}\ \bibnamefont {Mishustin}},\ and\ \bibinfo {author} {\bibfnamefont {D.~H.}\ \bibnamefont {Rischke}},\ }\bibfield  {title} {\bibinfo {title} {{Chiral phase transition within effective models with constituent quarks}},\ }\href {https://doi.org/10.1103/PhysRevC.64.045202} {\bibfield  {journal} {\bibinfo  {journal} {Phys. Rev. C}\ }\textbf {\bibinfo {volume} {64}},\ \bibinfo {pages} {045202} (\bibinfo {year} {2001})},\ \Eprint {https://arxiv.org/abs/nucl-th/0007030} {arXiv:nucl-th/0007030} \BibitemShut {NoStop}%
\bibitem [{\citenamefont {Schaefer}\ \emph {et~al.}(2007)\citenamefont {Schaefer}, \citenamefont {Pawlowski},\ and\ \citenamefont {Wambach}}]{Schaefer:2007pw}%
  \BibitemOpen
  \bibfield  {author} {\bibinfo {author} {\bibfnamefont {B.-J.}\ \bibnamefont {Schaefer}}, \bibinfo {author} {\bibfnamefont {J.~M.}\ \bibnamefont {Pawlowski}},\ and\ \bibinfo {author} {\bibfnamefont {J.}~\bibnamefont {Wambach}},\ }\bibfield  {title} {\bibinfo {title} {{The Phase Structure of the Polyakov--Quark-Meson Model}},\ }\href {https://doi.org/10.1103/PhysRevD.76.074023} {\bibfield  {journal} {\bibinfo  {journal} {Phys. Rev. D}\ }\textbf {\bibinfo {volume} {76}},\ \bibinfo {pages} {074023} (\bibinfo {year} {2007})},\ \Eprint {https://arxiv.org/abs/0704.3234} {arXiv:0704.3234 [hep-ph]} \BibitemShut {NoStop}%
\bibitem [{\citenamefont {Skokov}\ \emph {et~al.}(2010)\citenamefont {Skokov}, \citenamefont {Friman}, \citenamefont {Nakano}, \citenamefont {Redlich},\ and\ \citenamefont {Schaefer}}]{Skokov:2010sf}%
  \BibitemOpen
  \bibfield  {author} {\bibinfo {author} {\bibfnamefont {V.}~\bibnamefont {Skokov}}, \bibinfo {author} {\bibfnamefont {B.}~\bibnamefont {Friman}}, \bibinfo {author} {\bibfnamefont {E.}~\bibnamefont {Nakano}}, \bibinfo {author} {\bibfnamefont {K.}~\bibnamefont {Redlich}},\ and\ \bibinfo {author} {\bibfnamefont {B.~J.}\ \bibnamefont {Schaefer}},\ }\bibfield  {title} {\bibinfo {title} {{Vacuum fluctuations and the thermodynamics of chiral models}},\ }\href {https://doi.org/10.1103/PhysRevD.82.034029} {\bibfield  {journal} {\bibinfo  {journal} {Phys. Rev. D}\ }\textbf {\bibinfo {volume} {82}},\ \bibinfo {pages} {034029} (\bibinfo {year} {2010})},\ \Eprint {https://arxiv.org/abs/1005.3166} {arXiv:1005.3166 [hep-ph]} \BibitemShut {NoStop}%
\bibitem [{\citenamefont {Braun}\ \emph {et~al.}(2011)\citenamefont {Braun}, \citenamefont {Haas}, \citenamefont {Marhauser},\ and\ \citenamefont {Pawlowski}}]{Braun:2009gm}%
  \BibitemOpen
  \bibfield  {author} {\bibinfo {author} {\bibfnamefont {J.}~\bibnamefont {Braun}}, \bibinfo {author} {\bibfnamefont {L.~M.}\ \bibnamefont {Haas}}, \bibinfo {author} {\bibfnamefont {F.}~\bibnamefont {Marhauser}},\ and\ \bibinfo {author} {\bibfnamefont {J.~M.}\ \bibnamefont {Pawlowski}},\ }\bibfield  {title} {\bibinfo {title} {{Phase Structure of Two-Flavor QCD at Finite Chemical Potential}},\ }\href {https://doi.org/10.1103/PhysRevLett.106.022002} {\bibfield  {journal} {\bibinfo  {journal} {Phys. Rev. Lett.}\ }\textbf {\bibinfo {volume} {106}},\ \bibinfo {pages} {022002} (\bibinfo {year} {2011})},\ \Eprint {https://arxiv.org/abs/0908.0008} {arXiv:0908.0008 [hep-ph]} \BibitemShut {NoStop}%
\bibitem [{\citenamefont {Herbst}\ \emph {et~al.}(2011)\citenamefont {Herbst}, \citenamefont {Pawlowski},\ and\ \citenamefont {Schaefer}}]{Herbst:2010rf}%
  \BibitemOpen
  \bibfield  {author} {\bibinfo {author} {\bibfnamefont {T.~K.}\ \bibnamefont {Herbst}}, \bibinfo {author} {\bibfnamefont {J.~M.}\ \bibnamefont {Pawlowski}},\ and\ \bibinfo {author} {\bibfnamefont {B.-J.}\ \bibnamefont {Schaefer}},\ }\bibfield  {title} {\bibinfo {title} {{The phase structure of the Polyakov{\textendash}quark{\textendash}meson model beyond mean field}},\ }\href {https://doi.org/10.1016/j.physletb.2010.12.003} {\bibfield  {journal} {\bibinfo  {journal} {Phys. Lett. B}\ }\textbf {\bibinfo {volume} {696}},\ \bibinfo {pages} {58} (\bibinfo {year} {2011})},\ \Eprint {https://arxiv.org/abs/1008.0081} {arXiv:1008.0081 [hep-ph]} \BibitemShut {NoStop}%
\bibitem [{\citenamefont {Lawson}\ and\ \citenamefont {Tang}(1949)}]{Lawson:1949ce}%
  \BibitemOpen
  \bibfield  {author} {\bibinfo {author} {\bibfnamefont {A.~W.}\ \bibnamefont {Lawson}}\ and\ \bibinfo {author} {\bibfnamefont {T.-Y.}\ \bibnamefont {Tang}},\ }\bibfield  {title} {\bibinfo {title} {{Concerning the High Pressure Allotropic Modification of Cerium}},\ }\href {https://doi.org/10.1103/PhysRev.76.301} {\bibfield  {journal} {\bibinfo  {journal} {Phys. Rev.}\ }\textbf {\bibinfo {volume} {76}},\ \bibinfo {pages} {301} (\bibinfo {year} {1949})}\BibitemShut {NoStop}%
\bibitem [{\citenamefont {Allen}\ and\ \citenamefont {Martin}(1982)}]{Allen:1982kv}%
  \BibitemOpen
  \bibfield  {author} {\bibinfo {author} {\bibfnamefont {J.~W.}\ \bibnamefont {Allen}}\ and\ \bibinfo {author} {\bibfnamefont {R.~M.}\ \bibnamefont {Martin}},\ }\bibfield  {title} {\bibinfo {title} {{Kondo Volume Collapse and the $\gamma\to\alpha$ Transition in Cerium}},\ }\href {https://doi.org/10.1103/PhysRevLett.49.1106} {\bibfield  {journal} {\bibinfo  {journal} {Phys. Rev. Lett.}\ }\textbf {\bibinfo {volume} {49}},\ \bibinfo {pages} {1106} (\bibinfo {year} {1982})}\BibitemShut {NoStop}%
\bibitem [{\citenamefont {Limelette}\ \emph {et~al.}(2003)\citenamefont {Limelette}, \citenamefont {Georges}, \citenamefont {J{\'e}rome}, \citenamefont {Wzietek}, \citenamefont {Metcalf},\ and\ \citenamefont {Honig}}]{Limelette:2003mt}%
  \BibitemOpen
  \bibfield  {author} {\bibinfo {author} {\bibfnamefont {P.}~\bibnamefont {Limelette}}, \bibinfo {author} {\bibfnamefont {A.}~\bibnamefont {Georges}}, \bibinfo {author} {\bibfnamefont {D.}~\bibnamefont {J{\'e}rome}}, \bibinfo {author} {\bibfnamefont {P.}~\bibnamefont {Wzietek}}, \bibinfo {author} {\bibfnamefont {P.}~\bibnamefont {Metcalf}},\ and\ \bibinfo {author} {\bibfnamefont {J.~M.}\ \bibnamefont {Honig}},\ }\bibfield  {title} {\bibinfo {title} {{Universality and Critical Behavior at the Mott Transition}},\ }\href {https://doi.org/10.1126/science.1088386} {\bibfield  {journal} {\bibinfo  {journal} {Science}\ }\textbf {\bibinfo {volume} {302}},\ \bibinfo {pages} {89} (\bibinfo {year} {2003})}\BibitemShut {NoStop}%
\bibitem [{\citenamefont {Siemens}(1983)}]{Siemens:1983lg}%
  \BibitemOpen
  \bibfield  {author} {\bibinfo {author} {\bibfnamefont {P.~J.}\ \bibnamefont {Siemens}},\ }\bibfield  {title} {\bibinfo {title} {{Liquid-gas phase transition in nuclear matter}},\ }\href {https://doi.org/10.1038/305410a0} {\bibfield  {journal} {\bibinfo  {journal} {Nature}\ }\textbf {\bibinfo {volume} {305}},\ \bibinfo {pages} {410} (\bibinfo {year} {1983})}\BibitemShut {NoStop}%
\bibitem [{\citenamefont {Pochodzalla}(1995)}]{Pochodzalla:1995xy}%
  \BibitemOpen
  \bibfield  {author} {\bibinfo {author} {\bibfnamefont {J.~e.~a.}\ \bibnamefont {Pochodzalla}} (\bibinfo {collaboration} {ALADIN}),\ }\bibfield  {title} {\bibinfo {title} {{Probing the Nuclear Liquid-Gas Phase Transition}},\ }\href {https://doi.org/10.1103/PhysRevLett.75.1040} {\bibfield  {journal} {\bibinfo  {journal} {Phys. Rev. Lett.}\ }\textbf {\bibinfo {volume} {75}},\ \bibinfo {pages} {1040} (\bibinfo {year} {1995})}\BibitemShut {NoStop}%
\bibitem [{\citenamefont {Chomaz}\ \emph {et~al.}(2004)\citenamefont {Chomaz}, \citenamefont {Colonna},\ and\ \citenamefont {Randrup}}]{Chomaz:2003dz}%
  \BibitemOpen
  \bibfield  {author} {\bibinfo {author} {\bibfnamefont {P.}~\bibnamefont {Chomaz}}, \bibinfo {author} {\bibfnamefont {M.}~\bibnamefont {Colonna}},\ and\ \bibinfo {author} {\bibfnamefont {J.}~\bibnamefont {Randrup}},\ }\bibfield  {title} {\bibinfo {title} {{Nuclear spinodal fragmentation}},\ }\href {https://doi.org/10.1016/j.physrep.2003.09.006} {\bibfield  {journal} {\bibinfo  {journal} {Phys. Rept.}\ }\textbf {\bibinfo {volume} {389}},\ \bibinfo {pages} {263} (\bibinfo {year} {2004})}\BibitemShut {NoStop}%
\bibitem [{\citenamefont {Ebert}\ \emph {et~al.}(1999)\citenamefont {Ebert}, \citenamefont {Klimenko}, \citenamefont {Vdovichenko},\ and\ \citenamefont {Vshivtsev}}]{Ebert:1999ht}%
  \BibitemOpen
  \bibfield  {author} {\bibinfo {author} {\bibfnamefont {D.}~\bibnamefont {Ebert}}, \bibinfo {author} {\bibfnamefont {K.~G.}\ \bibnamefont {Klimenko}}, \bibinfo {author} {\bibfnamefont {M.~A.}\ \bibnamefont {Vdovichenko}},\ and\ \bibinfo {author} {\bibfnamefont {A.~S.}\ \bibnamefont {Vshivtsev}},\ }\bibfield  {title} {\bibinfo {title} {{Magnetic oscillations in dense cold quark matter with four-fermion interactions}},\ }\href {https://doi.org/10.1103/PhysRevD.61.025005} {\bibfield  {journal} {\bibinfo  {journal} {Phys. Rev. D}\ }\textbf {\bibinfo {volume} {61}},\ \bibinfo {pages} {025005} (\bibinfo {year} {1999})}\BibitemShut {NoStop}%
\bibitem [{\citenamefont {Andersen}\ \emph {et~al.}(2016)\citenamefont {Andersen}, \citenamefont {Naylor},\ and\ \citenamefont {Tranberg}}]{Andersen:2014xxa}%
  \BibitemOpen
  \bibfield  {author} {\bibinfo {author} {\bibfnamefont {J.~O.}\ \bibnamefont {Andersen}}, \bibinfo {author} {\bibfnamefont {W.~R.}\ \bibnamefont {Naylor}},\ and\ \bibinfo {author} {\bibfnamefont {A.}~\bibnamefont {Tranberg}},\ }\bibfield  {title} {\bibinfo {title} {{Phase diagram of QCD in a magnetic field: A review}},\ }\href {https://doi.org/10.1103/RevModPhys.88.025001} {\bibfield  {journal} {\bibinfo  {journal} {Rev. Mod. Phys.}\ }\textbf {\bibinfo {volume} {88}},\ \bibinfo {pages} {025001} (\bibinfo {year} {2016})},\ \Eprint {https://arxiv.org/abs/1411.7176} {arXiv:1411.7176 [hep-ph]} \BibitemShut {NoStop}%
\bibitem [{\citenamefont {Berges}\ \emph {et~al.}(2002)\citenamefont {Berges}, \citenamefont {Tetradis},\ and\ \citenamefont {Wetterich}}]{Berges:2000ew}%
  \BibitemOpen
  \bibfield  {author} {\bibinfo {author} {\bibfnamefont {J.}~\bibnamefont {Berges}}, \bibinfo {author} {\bibfnamefont {N.}~\bibnamefont {Tetradis}},\ and\ \bibinfo {author} {\bibfnamefont {C.}~\bibnamefont {Wetterich}},\ }\bibfield  {title} {\bibinfo {title} {{Nonperturbative renormalization flow in quantum field theory and statistical physics}},\ }\href {https://doi.org/10.1016/S0370-1573(01)00098-9} {\bibfield  {journal} {\bibinfo  {journal} {Phys. Rept.}\ }\textbf {\bibinfo {volume} {363}},\ \bibinfo {pages} {223} (\bibinfo {year} {2002})},\ \Eprint {https://arxiv.org/abs/hep-ph/0005122} {arXiv:hep-ph/0005122 [hep-ph]} \BibitemShut {NoStop}%
\bibitem [{\citenamefont {Pawlowski}(2007)}]{Pawlowski:2005xe}%
  \BibitemOpen
  \bibfield  {author} {\bibinfo {author} {\bibfnamefont {J.~M.}\ \bibnamefont {Pawlowski}},\ }\bibfield  {title} {\bibinfo {title} {{Aspects of the functional renormalisation group}},\ }\href {https://doi.org/10.1016/j.aop.2007.01.007} {\bibfield  {journal} {\bibinfo  {journal} {Annals Phys.}\ }\textbf {\bibinfo {volume} {322}},\ \bibinfo {pages} {2831} (\bibinfo {year} {2007})},\ \Eprint {https://arxiv.org/abs/hep-th/0512261} {arXiv:hep-th/0512261 [hep-th]} \BibitemShut {NoStop}%
\bibitem [{\citenamefont {Gies}(2012)}]{Gies:2006wv}%
  \BibitemOpen
  \bibfield  {author} {\bibinfo {author} {\bibfnamefont {H.}~\bibnamefont {Gies}},\ }\bibfield  {title} {\bibinfo {title} {{Introduction to the functional RG and applications to gauge theories}},\ }\bibfield  {booktitle} {\emph {\bibinfo {booktitle} {{ECT* School on Renormalization Group and Effective Field Theory Approaches to Many-Body Systems Trento, Italy, February 27-March 10, 2006}}},\ }\href {https://doi.org/10.1007/978-3-642-27320-9_6} {\bibfield  {journal} {\bibinfo  {journal} {Lect. Notes Phys.}\ }\textbf {\bibinfo {volume} {852}},\ \bibinfo {pages} {287} (\bibinfo {year} {2012})},\ \Eprint {https://arxiv.org/abs/hep-ph/0611146} {arXiv:hep-ph/0611146 [hep-ph]} \BibitemShut {NoStop}%
\bibitem [{\citenamefont {Braun}(2012)}]{Braun:2011pp}%
  \BibitemOpen
  \bibfield  {author} {\bibinfo {author} {\bibfnamefont {J.}~\bibnamefont {Braun}},\ }\bibfield  {title} {\bibinfo {title} {{Fermion Interactions and Universal Behavior in Strongly Interacting Theories}},\ }\href {https://doi.org/10.1088/0954-3899/39/3/033001} {\bibfield  {journal} {\bibinfo  {journal} {J. Phys.}\ }\textbf {\bibinfo {volume} {G39}},\ \bibinfo {pages} {033001} (\bibinfo {year} {2012})},\ \Eprint {https://arxiv.org/abs/1108.4449} {arXiv:1108.4449 [hep-ph]} \BibitemShut {NoStop}%
\bibitem [{\citenamefont {Dupuis}\ \emph {et~al.}(2021)\citenamefont {Dupuis}, \citenamefont {Canet}, \citenamefont {Eichhorn}, \citenamefont {Metzner}, \citenamefont {Pawlowski}, \citenamefont {Tissier},\ and\ \citenamefont {Wschebor}}]{Dupuis:2020fhh}%
  \BibitemOpen
  \bibfield  {author} {\bibinfo {author} {\bibfnamefont {N.}~\bibnamefont {Dupuis}}, \bibinfo {author} {\bibfnamefont {L.}~\bibnamefont {Canet}}, \bibinfo {author} {\bibfnamefont {A.}~\bibnamefont {Eichhorn}}, \bibinfo {author} {\bibfnamefont {W.}~\bibnamefont {Metzner}}, \bibinfo {author} {\bibfnamefont {J.~M.}\ \bibnamefont {Pawlowski}}, \bibinfo {author} {\bibfnamefont {M.}~\bibnamefont {Tissier}},\ and\ \bibinfo {author} {\bibfnamefont {N.}~\bibnamefont {Wschebor}},\ }\bibfield  {title} {\bibinfo {title} {{The nonperturbative functional renormalization group and its applications}},\ }\href {https://doi.org/10.1016/j.physrep.2021.01.001} {\bibfield  {journal} {\bibinfo  {journal} {Phys. Rept.}\ }\textbf {\bibinfo {volume} {910}},\ \bibinfo {pages} {1} (\bibinfo {year} {2021})},\ \Eprint {https://arxiv.org/abs/2006.04853} {arXiv:2006.04853 [cond-mat.stat-mech]} \BibitemShut {NoStop}%
\bibitem [{\citenamefont {Tetradis}\ and\ \citenamefont {Wetterich}(1992)}]{Tetradis:1992qt}%
  \BibitemOpen
  \bibfield  {author} {\bibinfo {author} {\bibfnamefont {N.}~\bibnamefont {Tetradis}}\ and\ \bibinfo {author} {\bibfnamefont {C.}~\bibnamefont {Wetterich}},\ }\bibfield  {title} {\bibinfo {title} {{Scale dependence of the average potential around the maximum in phi**4 theories}},\ }\href {https://doi.org/10.1016/0550-3213(92)90676-3} {\bibfield  {journal} {\bibinfo  {journal} {Nucl. Phys. B}\ }\textbf {\bibinfo {volume} {383}},\ \bibinfo {pages} {197} (\bibinfo {year} {1992})}\BibitemShut {NoStop}%
\bibitem [{\citenamefont {Litim}\ \emph {et~al.}(2006)\citenamefont {Litim}, \citenamefont {Pawlowski},\ and\ \citenamefont {Vergara}}]{Litim:2006nn}%
  \BibitemOpen
  \bibfield  {author} {\bibinfo {author} {\bibfnamefont {D.~F.}\ \bibnamefont {Litim}}, \bibinfo {author} {\bibfnamefont {J.~M.}\ \bibnamefont {Pawlowski}},\ and\ \bibinfo {author} {\bibfnamefont {L.}~\bibnamefont {Vergara}},\ }\href {https://inspirehep.net/record/710544/files/arXiv:hep-th_0602140.pdf?version=2} {\bibinfo {title} {{Convexity of the effective action from functional flows}}} (\bibinfo {year} {2006}),\ \Eprint {https://arxiv.org/abs/hep-th/0602140} {arXiv:hep-th/0602140 [hep-th]} \BibitemShut {NoStop}%
\bibitem [{\citenamefont {Basar}\ and\ \citenamefont {Dunne}(2008)}]{Basar:2008im}%
  \BibitemOpen
  \bibfield  {author} {\bibinfo {author} {\bibfnamefont {G.}~\bibnamefont {Basar}}\ and\ \bibinfo {author} {\bibfnamefont {G.~V.}\ \bibnamefont {Dunne}},\ }\bibfield  {title} {\bibinfo {title} {{Self-consistent crystalline condensate in chiral Gross-Neveu and Bogoliubov-de Gennes systems}},\ }\href {https://doi.org/10.1103/PhysRevLett.100.200404} {\bibfield  {journal} {\bibinfo  {journal} {Phys. Rev. Lett.}\ }\textbf {\bibinfo {volume} {100}},\ \bibinfo {pages} {200404} (\bibinfo {year} {2008})},\ \Eprint {https://arxiv.org/abs/0803.1501} {arXiv:0803.1501 [hep-th]} \BibitemShut {NoStop}%
\bibitem [{\citenamefont {Nickel}(2009{\natexlab{a}})}]{Nickel:2009ke}%
  \BibitemOpen
  \bibfield  {author} {\bibinfo {author} {\bibfnamefont {D.}~\bibnamefont {Nickel}},\ }\bibfield  {title} {\bibinfo {title} {{How many phases meet at the chiral critical point?}},\ }\href {https://doi.org/10.1103/PhysRevLett.103.072301} {\bibfield  {journal} {\bibinfo  {journal} {Phys. Rev. Lett.}\ }\textbf {\bibinfo {volume} {103}},\ \bibinfo {pages} {072301} (\bibinfo {year} {2009}{\natexlab{a}})},\ \Eprint {https://arxiv.org/abs/0902.1778} {arXiv:0902.1778 [hep-ph]} \BibitemShut {NoStop}%
\bibitem [{\citenamefont {Nickel}(2009{\natexlab{b}})}]{Nickel:2009wj}%
  \BibitemOpen
  \bibfield  {author} {\bibinfo {author} {\bibfnamefont {D.}~\bibnamefont {Nickel}},\ }\bibfield  {title} {\bibinfo {title} {{Inhomogeneous phases in the Nambu-Jona-Lasino and quark-meson model}},\ }\href {https://doi.org/10.1103/PhysRevD.80.074025} {\bibfield  {journal} {\bibinfo  {journal} {Phys. Rev. D}\ }\textbf {\bibinfo {volume} {80}},\ \bibinfo {pages} {074025} (\bibinfo {year} {2009}{\natexlab{b}})},\ \Eprint {https://arxiv.org/abs/0906.5295} {arXiv:0906.5295 [hep-ph]} \BibitemShut {NoStop}%
\bibitem [{\citenamefont {Carignano}\ \emph {et~al.}(2014)\citenamefont {Carignano}, \citenamefont {Buballa},\ and\ \citenamefont {Schaefer}}]{Carignano:2014jla}%
  \BibitemOpen
  \bibfield  {author} {\bibinfo {author} {\bibfnamefont {S.}~\bibnamefont {Carignano}}, \bibinfo {author} {\bibfnamefont {M.}~\bibnamefont {Buballa}},\ and\ \bibinfo {author} {\bibfnamefont {B.-J.}\ \bibnamefont {Schaefer}},\ }\bibfield  {title} {\bibinfo {title} {{Inhomogeneous phases in the quark-meson model with vacuum fluctuations}},\ }\href {https://doi.org/10.1103/PhysRevD.90.014033} {\bibfield  {journal} {\bibinfo  {journal} {Phys. Rev. D}\ }\textbf {\bibinfo {volume} {90}},\ \bibinfo {pages} {014033} (\bibinfo {year} {2014})},\ \Eprint {https://arxiv.org/abs/1404.0057} {arXiv:1404.0057 [hep-ph]} \BibitemShut {NoStop}%
\bibitem [{\citenamefont {Buballa}\ and\ \citenamefont {Carignano}(2015)}]{Buballa:2014tba}%
  \BibitemOpen
  \bibfield  {author} {\bibinfo {author} {\bibfnamefont {M.}~\bibnamefont {Buballa}}\ and\ \bibinfo {author} {\bibfnamefont {S.}~\bibnamefont {Carignano}},\ }\bibfield  {title} {\bibinfo {title} {{Inhomogeneous chiral condensates}},\ }\href {https://doi.org/10.1016/j.ppnp.2014.11.001} {\bibfield  {journal} {\bibinfo  {journal} {Prog. Part. Nucl. Phys.}\ }\textbf {\bibinfo {volume} {81}},\ \bibinfo {pages} {39} (\bibinfo {year} {2015})},\ \Eprint {https://arxiv.org/abs/1406.1367} {arXiv:1406.1367 [hep-ph]} \BibitemShut {NoStop}%
\bibitem [{\citenamefont {Buballa}\ \emph {et~al.}(2021)\citenamefont {Buballa}, \citenamefont {Kurth}, \citenamefont {Wagner},\ and\ \citenamefont {Winstel}}]{Buballa:2020nsi}%
  \BibitemOpen
  \bibfield  {author} {\bibinfo {author} {\bibfnamefont {M.}~\bibnamefont {Buballa}}, \bibinfo {author} {\bibfnamefont {L.}~\bibnamefont {Kurth}}, \bibinfo {author} {\bibfnamefont {M.}~\bibnamefont {Wagner}},\ and\ \bibinfo {author} {\bibfnamefont {M.}~\bibnamefont {Winstel}},\ }\bibfield  {title} {\bibinfo {title} {{Regulator dependence of inhomogeneous phases in the ( 2+1 )-dimensional Gross-Neveu model}},\ }\href {https://doi.org/10.1103/PhysRevD.103.034503} {\bibfield  {journal} {\bibinfo  {journal} {Phys. Rev. D}\ }\textbf {\bibinfo {volume} {103}},\ \bibinfo {pages} {034503} (\bibinfo {year} {2021})},\ \Eprint {https://arxiv.org/abs/2012.09588} {arXiv:2012.09588 [hep-lat]} \BibitemShut {NoStop}%
\bibitem [{\citenamefont {Pannullo}\ and\ \citenamefont {Winstel}(2023)}]{Pannullo:2023one}%
  \BibitemOpen
  \bibfield  {author} {\bibinfo {author} {\bibfnamefont {L.}~\bibnamefont {Pannullo}}\ and\ \bibinfo {author} {\bibfnamefont {M.}~\bibnamefont {Winstel}},\ }\bibfield  {title} {\bibinfo {title} {{Absence of inhomogeneous chiral phases in (2+1)-dimensional four-fermion and Yukawa models}},\ }\href {https://doi.org/10.1103/PhysRevD.108.036011} {\bibfield  {journal} {\bibinfo  {journal} {Phys. Rev. D}\ }\textbf {\bibinfo {volume} {108}},\ \bibinfo {pages} {036011} (\bibinfo {year} {2023})},\ \Eprint {https://arxiv.org/abs/2305.09444} {arXiv:2305.09444 [hep-ph]} \BibitemShut {NoStop}%
\bibitem [{\citenamefont {Braun}\ \emph {et~al.}(2015)\citenamefont {Braun}, \citenamefont {Finkbeiner}, \citenamefont {Karbstein},\ and\ \citenamefont {Roscher}}]{Braun:2014fga}%
  \BibitemOpen
  \bibfield  {author} {\bibinfo {author} {\bibfnamefont {J.}~\bibnamefont {Braun}}, \bibinfo {author} {\bibfnamefont {S.}~\bibnamefont {Finkbeiner}}, \bibinfo {author} {\bibfnamefont {F.}~\bibnamefont {Karbstein}},\ and\ \bibinfo {author} {\bibfnamefont {D.}~\bibnamefont {Roscher}},\ }\bibfield  {title} {\bibinfo {title} {{Search for inhomogeneous phases in fermionic models}},\ }\href {https://doi.org/10.1103/PhysRevD.91.116006} {\bibfield  {journal} {\bibinfo  {journal} {Phys. Rev. D}\ }\textbf {\bibinfo {volume} {91}},\ \bibinfo {pages} {116006} (\bibinfo {year} {2015})},\ \Eprint {https://arxiv.org/abs/1410.8181} {arXiv:1410.8181 [hep-ph]} \BibitemShut {NoStop}%
\bibitem [{\citenamefont {Hidaka}\ \emph {et~al.}(2015)\citenamefont {Hidaka}, \citenamefont {Kamikado}, \citenamefont {Kanazawa},\ and\ \citenamefont {Noumi}}]{Hidaka:2015xza}%
  \BibitemOpen
  \bibfield  {author} {\bibinfo {author} {\bibfnamefont {Y.}~\bibnamefont {Hidaka}}, \bibinfo {author} {\bibfnamefont {K.}~\bibnamefont {Kamikado}}, \bibinfo {author} {\bibfnamefont {T.}~\bibnamefont {Kanazawa}},\ and\ \bibinfo {author} {\bibfnamefont {T.}~\bibnamefont {Noumi}},\ }\bibfield  {title} {\bibinfo {title} {{Phonons, pions and quasi-long-range order in spatially modulated chiral condensates}},\ }\href {https://doi.org/10.1103/PhysRevD.92.034003} {\bibfield  {journal} {\bibinfo  {journal} {Phys. Rev. D}\ }\textbf {\bibinfo {volume} {92}},\ \bibinfo {pages} {034003} (\bibinfo {year} {2015})},\ \Eprint {https://arxiv.org/abs/1505.00848} {arXiv:1505.00848 [hep-ph]} \BibitemShut {NoStop}%
\bibitem [{\citenamefont {Lee}\ \emph {et~al.}(2015)\citenamefont {Lee}, \citenamefont {Nakano}, \citenamefont {Tsue}, \citenamefont {Tatsumi},\ and\ \citenamefont {Friman}}]{Lee:2015bva}%
  \BibitemOpen
  \bibfield  {author} {\bibinfo {author} {\bibfnamefont {T.-G.}\ \bibnamefont {Lee}}, \bibinfo {author} {\bibfnamefont {E.}~\bibnamefont {Nakano}}, \bibinfo {author} {\bibfnamefont {Y.}~\bibnamefont {Tsue}}, \bibinfo {author} {\bibfnamefont {T.}~\bibnamefont {Tatsumi}},\ and\ \bibinfo {author} {\bibfnamefont {B.}~\bibnamefont {Friman}},\ }\bibfield  {title} {\bibinfo {title} {{Landau-Peierls instability in a Fulde-Ferrell type inhomogeneous chiral condensed phase}},\ }\href {https://doi.org/10.1103/PhysRevD.92.034024} {\bibfield  {journal} {\bibinfo  {journal} {Phys. Rev. D}\ }\textbf {\bibinfo {volume} {92}},\ \bibinfo {pages} {034024} (\bibinfo {year} {2015})},\ \Eprint {https://arxiv.org/abs/1504.03185} {arXiv:1504.03185 [hep-ph]} \BibitemShut {NoStop}%
\bibitem [{\citenamefont {Roscher}\ \emph {et~al.}(2015)\citenamefont {Roscher}, \citenamefont {Braun},\ and\ \citenamefont {Drut}}]{Roscher:2015xha}%
  \BibitemOpen
  \bibfield  {author} {\bibinfo {author} {\bibfnamefont {D.}~\bibnamefont {Roscher}}, \bibinfo {author} {\bibfnamefont {J.}~\bibnamefont {Braun}},\ and\ \bibinfo {author} {\bibfnamefont {J.~E.}\ \bibnamefont {Drut}},\ }\bibfield  {title} {\bibinfo {title} {{Phase structure of mass- and spin-imbalanced unitary Fermi gases}},\ }\href {https://doi.org/10.1103/PhysRevA.91.053611} {\bibfield  {journal} {\bibinfo  {journal} {Phys. Rev. A}\ }\textbf {\bibinfo {volume} {91}},\ \bibinfo {pages} {053611} (\bibinfo {year} {2015})},\ \Eprint {https://arxiv.org/abs/1501.05544} {arXiv:1501.05544 [cond-mat.quant-gas]} \BibitemShut {NoStop}%
\bibitem [{\citenamefont {Pisarski}\ \emph {et~al.}(2019)\citenamefont {Pisarski}, \citenamefont {Skokov},\ and\ \citenamefont {Tsvelik}}]{Pisarski:2018bct}%
  \BibitemOpen
  \bibfield  {author} {\bibinfo {author} {\bibfnamefont {R.~D.}\ \bibnamefont {Pisarski}}, \bibinfo {author} {\bibfnamefont {V.~V.}\ \bibnamefont {Skokov}},\ and\ \bibinfo {author} {\bibfnamefont {A.~M.}\ \bibnamefont {Tsvelik}},\ }\bibfield  {title} {\bibinfo {title} {{Fluctuations in cool quark matter and the phase diagram of Quantum Chromodynamics}},\ }\href {https://doi.org/10.1103/PhysRevD.99.074025} {\bibfield  {journal} {\bibinfo  {journal} {Phys. Rev. D}\ }\textbf {\bibinfo {volume} {99}},\ \bibinfo {pages} {074025} (\bibinfo {year} {2019})},\ \Eprint {https://arxiv.org/abs/1801.08156} {arXiv:1801.08156 [hep-ph]} \BibitemShut {NoStop}%
\bibitem [{\citenamefont {Lenz}\ \emph {et~al.}(2020)\citenamefont {Lenz}, \citenamefont {Pannullo}, \citenamefont {Wagner}, \citenamefont {Wellegehausen},\ and\ \citenamefont {Wipf}}]{Lenz:2020bxk}%
  \BibitemOpen
  \bibfield  {author} {\bibinfo {author} {\bibfnamefont {J.}~\bibnamefont {Lenz}}, \bibinfo {author} {\bibfnamefont {L.}~\bibnamefont {Pannullo}}, \bibinfo {author} {\bibfnamefont {M.}~\bibnamefont {Wagner}}, \bibinfo {author} {\bibfnamefont {B.}~\bibnamefont {Wellegehausen}},\ and\ \bibinfo {author} {\bibfnamefont {A.}~\bibnamefont {Wipf}},\ }\bibfield  {title} {\bibinfo {title} {{Inhomogeneous phases in the Gross-Neveu model in 1+1 dimensions at finite number of flavors}},\ }\href {https://doi.org/10.1103/PhysRevD.101.094512} {\bibfield  {journal} {\bibinfo  {journal} {Phys. Rev. D}\ }\textbf {\bibinfo {volume} {101}},\ \bibinfo {pages} {094512} (\bibinfo {year} {2020})},\ \Eprint {https://arxiv.org/abs/2004.00295} {arXiv:2004.00295 [hep-lat]} \BibitemShut {NoStop}%
\bibitem [{\citenamefont {Pisarski}\ and\ \citenamefont {Rennecke}(2021)}]{Pisarski:2021qof}%
  \BibitemOpen
  \bibfield  {author} {\bibinfo {author} {\bibfnamefont {R.~D.}\ \bibnamefont {Pisarski}}\ and\ \bibinfo {author} {\bibfnamefont {F.}~\bibnamefont {Rennecke}},\ }\bibfield  {title} {\bibinfo {title} {{Signatures of Moat Regimes in Heavy-Ion Collisions}},\ }\href {https://doi.org/10.1103/PhysRevLett.127.152302} {\bibfield  {journal} {\bibinfo  {journal} {Phys. Rev. Lett.}\ }\textbf {\bibinfo {volume} {127}},\ \bibinfo {pages} {152302} (\bibinfo {year} {2021})},\ \Eprint {https://arxiv.org/abs/2103.06890} {arXiv:2103.06890 [hep-ph]} \BibitemShut {NoStop}%
\bibitem [{\citenamefont {Stoll}\ \emph {et~al.}(2021)\citenamefont {Stoll}, \citenamefont {Zorbach}, \citenamefont {Koenigstein}, \citenamefont {Steil},\ and\ \citenamefont {Rechenberger}}]{Stoll:2021ori}%
  \BibitemOpen
  \bibfield  {author} {\bibinfo {author} {\bibfnamefont {J.}~\bibnamefont {Stoll}}, \bibinfo {author} {\bibfnamefont {N.}~\bibnamefont {Zorbach}}, \bibinfo {author} {\bibfnamefont {A.}~\bibnamefont {Koenigstein}}, \bibinfo {author} {\bibfnamefont {M.~J.}\ \bibnamefont {Steil}},\ and\ \bibinfo {author} {\bibfnamefont {S.}~\bibnamefont {Rechenberger}},\ }\href@noop {} {\bibinfo {title} {{Bosonic fluctuations in the $( 1 + 1 )$-dimensional Gross-Neveu(-Yukawa) model at varying $\mu$ and $T$ and finite $N$}}} (\bibinfo {year} {2021}),\ \Eprint {https://arxiv.org/abs/2108.10616} {arXiv:2108.10616 [hep-ph]} \BibitemShut {NoStop}%
\bibitem [{\citenamefont {Haensch}\ \emph {et~al.}(2024)\citenamefont {Haensch}, \citenamefont {Rennecke},\ and\ \citenamefont {von Smekal}}]{Haensch:2023sig}%
  \BibitemOpen
  \bibfield  {author} {\bibinfo {author} {\bibfnamefont {M.}~\bibnamefont {Haensch}}, \bibinfo {author} {\bibfnamefont {F.}~\bibnamefont {Rennecke}},\ and\ \bibinfo {author} {\bibfnamefont {L.}~\bibnamefont {von Smekal}},\ }\bibfield  {title} {\bibinfo {title} {{Medium induced mixing, spatial modulations, and critical modes in QCD}},\ }\href {https://doi.org/10.1103/PhysRevD.110.036018} {\bibfield  {journal} {\bibinfo  {journal} {Phys. Rev. D}\ }\textbf {\bibinfo {volume} {110}},\ \bibinfo {pages} {036018} (\bibinfo {year} {2024})},\ \Eprint {https://arxiv.org/abs/2308.16244} {arXiv:2308.16244 [hep-ph]} \BibitemShut {NoStop}%
\bibitem [{\citenamefont {Rennecke}\ and\ \citenamefont {Yin}(2026)}]{Rennecke:2025kub}%
  \BibitemOpen
  \bibfield  {author} {\bibinfo {author} {\bibfnamefont {F.}~\bibnamefont {Rennecke}}\ and\ \bibinfo {author} {\bibfnamefont {S.}~\bibnamefont {Yin}},\ }\bibfield  {title} {\bibinfo {title} {{Dissecting the moat regime at low energies: Renormalization and the phase structure}},\ }\href {https://doi.org/10.1103/kms3-qz9r} {\bibfield  {journal} {\bibinfo  {journal} {Phys. Rev. D}\ }\textbf {\bibinfo {volume} {113}},\ \bibinfo {pages} {074015} (\bibinfo {year} {2026})},\ \Eprint {https://arxiv.org/abs/2510.06712} {arXiv:2510.06712 [hep-ph]} \BibitemShut {NoStop}%
\end{thebibliography}%


\end{document}